\documentclass[a4paper,fleqn]{cas-dc}

\usepackage[authoryear,longnamesfirst]{natbib}

\usepackage{float}
\usepackage{soul,xcolor}
\usepackage{pgfplots}
\pgfplotsset{compat=1.18}
\usepackage{tikz}
\usetikzlibrary{calc}

\usepackage{amsmath}
\usepackage{amssymb}
\usepackage{bm}
\usepackage{placeins}

\def\tsc#1{\csdef{#1}{\textsc{\lowercase{#1}}\xspace}}
\tsc{WGM}
\tsc{QE}

\begin{document}
\let\WriteBookmarks\relax
\def\floatpagepagefraction{1}
\def\textpagefraction{.001}

\shorttitle{}    

\shortauthors{}  

\title [mode = title]{Helical vortex breakdown in a hydropower draft tube : effect of the draft tube geometry and the operating point variation}  



%

\author[1]{Artur Gesla}[orcid=0009-0000-9520-8450]



\ead{artur.gesla@epfl.ch}


\credit{Conceptualization, Software, Investigation (lead), Writing – original draft}

\affiliation[1]{organization={Hydro Energy and Applied fluid Dynamics (HEAD) Laboratory, École Polytechnique
Fédérale de Lausanne (EPFL)},
            addressline={Station 9}, 
            city={Lausanne},
            postcode={1015}, 
            state={Vaud},
            country={Switzerland}            
            }

\author[1]{Yanis Pitaval}


\ead{yanis.pitaval@epfl.ch}


\credit{Investigation (supporting, parametric study)}


            \author[1]{Eunok Yim}[orcid=0000-0003-4776-1598]

\cormark[1]


\ead{eunok.yim@epfl.ch}


\credit{Conceptualization, Resources, Supervision, Writing – review \& editing}


\cortext[1]{Corresponding author}



\begin{abstract}
Flow in a draft tube of a hydropower turbine of Francis type can be modelled as a swirling jet profile developing in a conical diffuser. The axial pressure gradient imposed by the diverging section causes the breakdown of the vortex profile and onset of helical oscillation which saturates supercritically. The influence of the opening angle of the diverging section and the degree of swirl of the inlet profile on the stability of the helical disturbances is investigated in this article. It is shown that increasing the cone opening angle leads to the complete flow separation and the most unstable configuration is retrieved when the adverse axial pressure gradient is maximised by the effective flow cross section. 
\end{abstract}





\maketitle

%
%
%
%

 
\section{Introduction}\label{}
Hydropower refers to the conversion of the potential and kinetic energy of water into mechanical
power and, through a generator, into electricity. Among the principal
hydraulic machines used for this purpose, the Francis turbine is a reaction
turbine in which water is admitted around the runner, transfers its angular
momentum to the blades, and then leaves the machine through the draft tube.
Its main components include the spiral casing, wicket gates, runner and draft
tube. Francis turbines are widely used in hydroelectric installations because they can operate efficiently over a broad range of hydraulic heads and discharges. 

The draft tube is located downstream of the runner and decelerates the flow so that part of its remaining kinetic energy can be recovered as pressure. Away from the best-efficiency operating point, however, the runner may leave a significant residual swirl at the draft-tube inlet. The resulting flow can
support a rotating helical structure known as a vortex rope. This structure is
commonly associated with the azimuthal wavenumber $m=1$ and can generate
low-frequency pressure oscillations that reduce efficiency and increase the
unsteady mechanical loading of the turbine. Such vortex-rope structures are well established experimentally, particularly under part-load operating conditions. The vortex rope takes the form of a single helical structure as seen in the experimental visualisations of \cite{seidel2014dynamic,amini2023upper}. A broad review of the flow instabilities developing in the rotating machinery is given by \cite{escudier1987confined}.

The description adopted here -- a
helical $m=1$ mode arising from residual swirl under off-design conditions and
interpreted in connection with vortex breakdown -- follows the physical
framework taken by \citet{Gesla2026Vortex}.

Vortex breakdown has been studied extensively in canonical laminar vortex flows and swirling jets \citep{delbende1998absolute,ruith2003three,gallaire2006spiral,vyazmina2009bifurcation}. 
Different turbulence models were explored by \cite{Rukes2016} in the context of vortex breakdown. The vortex rope was proposed to be a global unstable mode by \cite{pasche2017part} and \cite{muller2021prediction}. The effects of the finite computational domain were emphasized by \cite{wang1997dynamics,wang1997effect} for a swirling solid body plug flow and more recently by \cite{Wang_Rusak_Gong_Liu_2016,Feng_Liu_Rusak_Wang_2018} and for a Lamb-Oseen vortex by \cite{Qiao_Shi_Meng_Wang_Liu_2025,QiaoPof2025}. 

The complete turbine is replaced by an axisymmetric model
of its draft tube, composed of a conical diffuser followed by a straight
cylindrical section. The inlet condition is prescribed using fitted axial and
azimuthal velocity profiles derived from experimental measurements downstream
of a Francis runner \citep{susan2006analysis}. Within this simplified laminar
setting, the stationary base flow is computed with \textsc{FreeFem++} and its
linear stability is analysed for azimuthal Fourier perturbations. The work
first reproduces the reference base flow and the critical Reynolds number of
the $m=1$ mode. It then examines mesh convergence, the effect of the draft tube cone
opening angle $\gamma$, the global stability map in the $(Re,\gamma)$ plane, the
combined influence of $(L_1,\gamma)$, and the change of operating point through
the interpolation parameter $\alpha$. These investigations extend the results of  \citet{Gesla2026Vortex} to a wider range of turbine operating points of the turbine and examine the sensitivity of the identified critical threshold to the variations in the diffuser cone geometry. Full-turbine simulations and turbulent stability modelling remain outside the scope of this work. Selected three-dimensional transient \textsc{OpenFOAM} simulations are nevertheless used at the end of the study to validate the
onset and saturation of periodic oscillations predicted by the linear stability
analysis.

\section{Numerical methods} \label{sec:num}
\begin{figure}
\centering
\includegraphics[width=\linewidth]{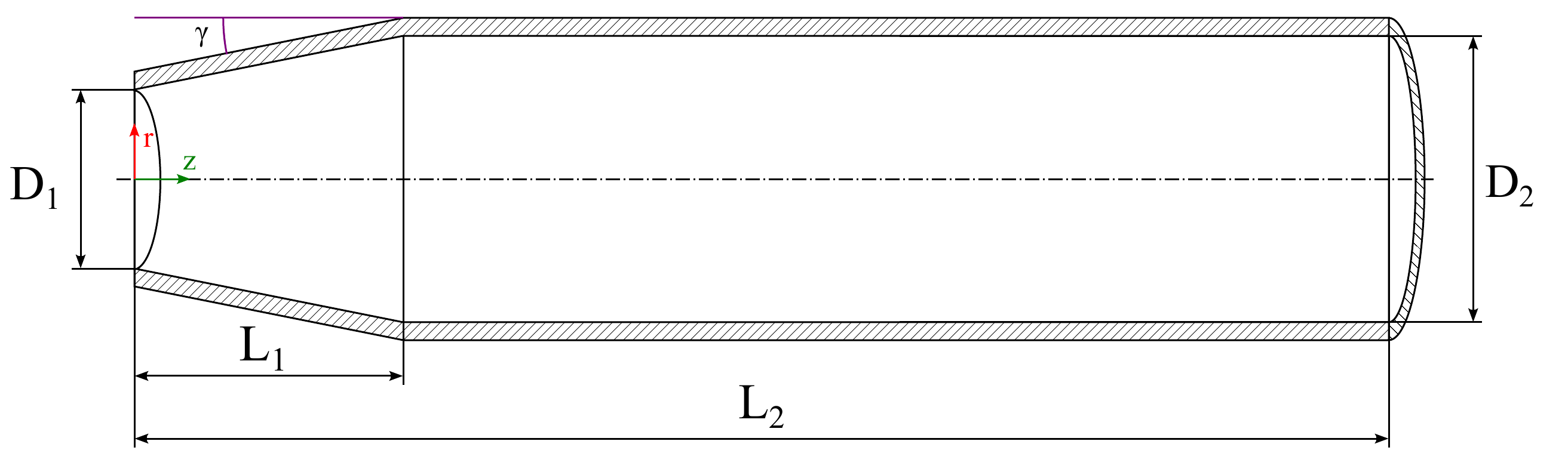}
\caption{Domain composed of a conical diffuser and a straight cylindrical section. Flow enters the domain on the left and exits on the right. Domain geometry follows the one of \cite{susan2010analysis} : $R_1 = D_1/2 = 1.063$, $R_2 = D_2/2 = 1.6$, $L_1 = 3.58$, $L_2 = 15$. Cone opening angle $\gamma$ is marked.
}
\label{fig:reference_domain}
\end{figure}

The simplified computational domain used is shown in
Figure~\ref{fig:reference_domain}. Its dimensions and inlet profiles follow
the reference configuration of \citet{susan2010analysis,Gesla2026Vortex}.

The flow is described in the meridional plane $(r,z)$, where $z$ is the axial coordinate and $r$ is the radial coordinate. Although the geometry and the base flow are axisymmetric, the azimuthal velocity component is not zero. The stationary velocity field is therefore written as
\begin{equation}
\bm{U}_0(r,z)
=
U_r(r,z)\bm{e}_r
+
U_\theta(r,z)\bm{e}_\theta
+
U_z(r,z)\bm{e}_z
\end{equation}
with associated pressure field $P_0(r,z)$.

At the inlet, the radial velocity is set to zero:
\begin{equation}
U_r^{in}(r)=0.
\end{equation}

The imposed azimuthal velocity profile is of the form
\begin{multline} \label{eq:inflowth}
U_\theta^{in}(r)
=
\Biggl[
\Omega_0 r
+
\Omega_1 \frac{r_1^2}{r}
\left(
1-\exp\left(-\frac{r^2}{r_1^2}\right)
\right)
\\
+
\Omega_2 \frac{r_2^2}{r}
\left(
1-\exp\left(-\frac{r^2}{r_2^2}\right)
\right)
\Biggr]\chi(r).
\end{multline}
where $\chi(r)$ is a regularization function used close to the wall to avoid discontinuities due to the fact that the velocity field numerically computed does not necessarily fit the border conditions in the vicinity of the wall.

The imposed axial velocity profile is
\begin{equation} \label{eq:inflowz}
U_z^{in}(r)
=
\left[
U_0
+
U_1 \exp\left(-\frac{r^2}{r_1^2}\right)
+
U_2 \exp\left(-\frac{r^2}{r_2^2}\right)
\right]\chi(r).
\end{equation}

The regularization function is defined as
\begin{equation}
\chi(r)
=
\frac{2}{1+\exp\left(\varepsilon \frac{r-R_1}{R_1}\right)}
-1.
\end{equation}

\begin{figure}
a) \raggedright
\includegraphics[width=\linewidth]{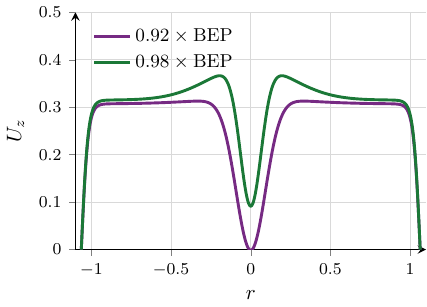}
%
%
%
b) \raggedright
\includegraphics[width=\linewidth]{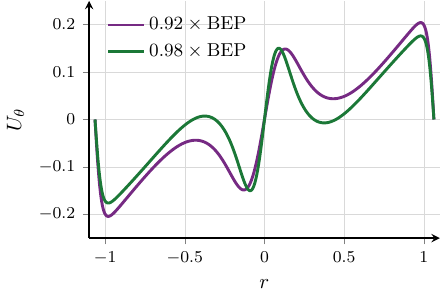}
        \caption{Inlet velocity profiles imposed at the inlet corresponding to two turbine operating points.
The green curve corresponds to $0.98\times$BEP and the purple curve
to $0.92\times$BEP.
 }
        \label{fig:inlet_profiles}
\end{figure}

This function is close to one in the core of the inlet and tends to zero near the wall. It therefore makes the imposed inlet profile compatible with the no-slip condition at the boundary. The parameter $\varepsilon$, fixed to 50 in this study, controls the steepness of the decay near the wall. The axial and azimuthal profiles used in the computations are shown in Figure~\ref{fig:inlet_profiles} and are fitted by \cite{susan2006analysis} to the experimentally measured data for a range of turbine operating conditions including the turbine best efficiency point (BEP), discharges below and above it. The resulting parameters are reproduced in table \ref{tab:alpha_parameters}.

Near the axis $r=0$, the analytical expression of $U_\theta^{in}$ contains terms proportional to $1/r$. To avoid a numerical singularity, its first Taylor expansion term is used at the inlet
\begin{equation}
U_\theta^{axis}(r)
=
(\Omega_0+\Omega_1+\Omega_2)r.
\end{equation}

All of the flow quantities are nondimensionalised as follows. 
Lengths are scaled by the runner radius
$R_0$, time by the inverse runner angular velocity $\Omega^{-1}$,
and velocities by $R_0\Omega$ and pressure is scaled by
$\rho R_0^2\Omega^2$.

Flow is governed by incompressible Navier-Stokes equations:
\begin{eqnarray} 
\frac{\partial {\bm u}}{\partial t} + ({\bm u}\cdot {\bm \nabla}){\bm u}& =&-{\bm \nabla}p + \frac{1}{Re}{\bm \nabla}^2 {\bm u}, \label{nseq}\\
{\bm \nabla} \cdot {\bm u}&=&0, \label{contieq}
\end{eqnarray}
where $Re=\Omega R^2_0/\nu$. 
Steady state solution and its stability are analysed 
by computing a weak formulation of \eqref{nseq}-\eqref{contieq} and discretising using finite element method as employed in the \textsc{FreeFem++} software \citep{freefem}. The computational mesh consists of triangular Taylor-Hood elements with P2–P1 polynomial orders corresponding to velocity and pressure. Size of the elements is approximately uniform in the domain. The characteristic size of the element is $1/n$ with $n$ being the approximate number of divisions of a unit length and characterising the mesh resolution. 

  Steady base flow solution $\left[ \bm U_b,p_b\right]$ of the nonlinear governing equations is identified with Newton--Raphson iterative procedure. Boundary conditions are of Dirichlet type on the inlet, no-slip on the solid wall and $u_r=0$, $u_{\theta}=0$, ${\partial u_z}/{\partial r}=0$ at the axis. Dirichlet conditions are enforced in \textsc{FreeFem++} with a penalty method.  
    Outlet condition is $ ({Re}^{-1}\bm \nabla \bm u -p \bm I)\cdot \bm n = 0 $
 where $\bm{n}$ is the outward unit normal and $\bm{I}$ is the identity tensor. This condition is imposed naturally by the finite element formulation.
  Linear stability of the base flow to infinitesimal perturbations is determined by linearising the governing equation
\begin{eqnarray} 
\label{lsa1}
\frac{\partial { \bm{{u}}}}{\partial t} + ({\bm U_b}\cdot {\bm \nabla}){\bm{{u}}}+ ({\bm{{u}}}\cdot {\bm \nabla}){\bm U_b} & =&-{\bm \nabla} p + \frac{1}{Re}{\bm \nabla}^2 {\bm{{u}}}, \\
{\bm \nabla} \cdot {\bm{{u}}}&=&0, \label{lsa2}
\end{eqnarray}
and assuming the form 
\begin{eqnarray} 
\bm u(r,\theta,z,t)= \bm {\hat{u}}(r,z) \exp(\mathrm{i}m\theta+\lambda t), \\
 p(r,\theta,z,t)=  {\hat{p}}(r,z) \exp(\mathrm{i}m\theta+\lambda t),
\end{eqnarray} 
where $m$ is the azimuthal wavenumber, $\lambda$ the complex frequency with homogeneous version of the base flow boundary conditions apart from the axis $r=0$ where the boundary condition depends on the value of $m$:
\begin{equation} \label{eq:bcevp}
	\begin{cases} 
		\hat{u}_r = \hat{u}_\theta = 0,\ \ \frac{\partial \hat{u}_z}{\partial r}=0  & m\text{ is even} ,\\
				\frac{\partial \hat{u}_r}{\partial r} = \frac{\partial \hat{u}_{\theta}}{\partial r} = 0,\ \ \hat{u}_z=0  & m\text{ is odd} .\\
	\end{cases}
\end{equation}
These conditions are enforced by the cylindrical geometry \citep{BatchelorGill1962}.

Finite element discretisation of \eqref{lsa1}-\eqref{lsa2} yields a generalised eigenvalue problem of the form 
\begin{equation}
\label{genevp}
 \bm A \bm{\hat{q}} = \lambda \bm B \bm{\hat{q}},
\end{equation}
where $\bm{\hat{q}} = [\bm{\hat{u}},{\hat{p}}] $.
A subset of eigenvalues of \eqref{genevp} nearest to a complex shift $\sigma$ is identified using the shift and invert procedure with the \textsc{ARPACK} library called directly from \textsc{FreeFem++}. Eigenvectors are normalised so that $\int \bm{\hat{u}}^*\cdot\bm{\hat{u}}\;r\,\mathrm{d}r\,\mathrm{d}z=1$ where $^*$ denotes complex conjugate.

Time integration of the Navier-Stokes equations is also {performed} with \textsc{OpenFOAM} finite volume code. In contrast with the finite-element calculations
performed with \textsc{FreeFem++}, \textsc{OpenFOAM} solves the
three-dimensional incompressible Navier--Stokes equations using a
finite-volume discretization. Transient simulations can therefore reproduce
the temporal evolution of the complete velocity field. This provides an
independent way of assessing whether the onset predicted by the linear
stability analysis is consistent with the three-dimensional simulations and,
above all, of determining whether a helical vortex rope develops and at
which characteristic frequency.
Backward differentiation formula of second order (BDF2) is used to advance the equations in time with $dt=0.05$ resulting in maximal Courant number $\text{CFL}\approx1.2$ for the finest mesh used. Boundary conditions are of Dirichlet type at the inlet, no-slip at the outer solid wall and zero gradient condition at the outlet.

\section{Base flow}
Base flow is computed with Newton-Raphson procedure for a given $Re$. Provided the initial guess is close enough to the solution, the iterative procedure converges to the machine precision in 7-8 iterations, with the last iterations exhibiting quadratic convergence (number of significant converged digits of the solution is doubled in each iteration). In order to visualise the flow, and in particular the recirculation regions often present in the vortex breakdown phenomena, meridional streamfunction $\psi(r,z)$ is introduced, defined by
\begin{equation}
rU_z=\partial_r\psi,
\qquad
rU_r=-\partial_z\psi.
\end{equation}
The streamlines are therefore the level curves $\psi(r,z)=\mathrm{constant}$. From the definition of $\psi$, one obtains
\begin{equation}
\Delta \psi
=
r
\left(
\partial_r U_z
-
\partial_z U_r
\right)
+
U_z.
\end{equation}

\begin{figure*}
\includegraphics[width=\linewidth]{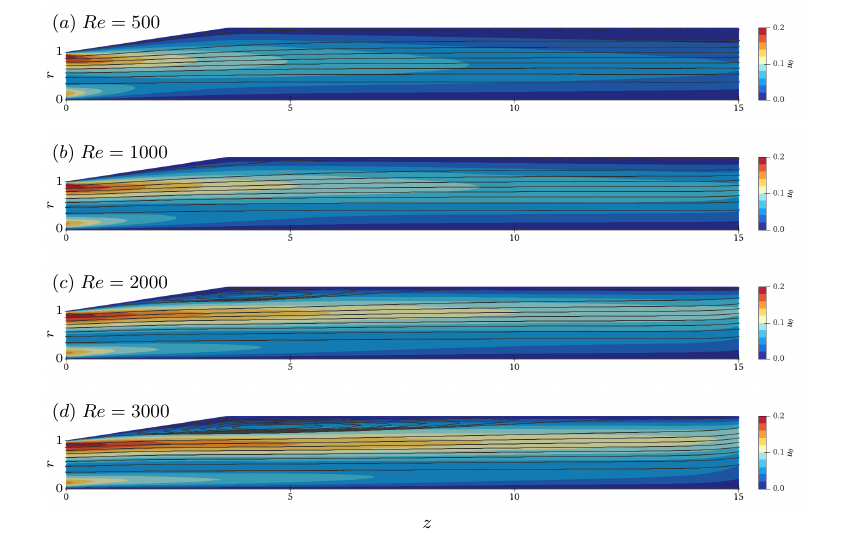}
\caption{ Stationary base flow for different Reynolds numbers. 
    The background represents $U_\theta$, while the black contours correspond to the meridional streamlines $\psi=\mathrm{constant}$. Isocontours plotted are $10$ streamlines between $0$ and $0.162$ and $120$ between $0.162$ and $0.40$ (few first visible isolines in this range correspond to the recirculation region).}
        \label{fig:baseflow_fig3}
\end{figure*}

This Poisson equation is solved as a post-processing step after the convergence of the Newton solver. The contours of $\psi$ are plotted and superimposed on the velocity fields (figure~\ref{fig:baseflow_fig3}) for a range of $Re$.

As the Reynolds number increases, the high-velocity region extends further downstream. This can be interpreted as a consequence of the decrease of the effective viscosity, since in the present nondimensional formulation $\nu=1/Re$. At low Reynolds number, viscous diffusion is stronger and momentum is redistributed more rapidly across the section. The velocity field therefore relaxes faster toward a smooth, fully developed profile. At larger Reynolds number, viscous diffusion is weaker and the inlet momentum persists over a longer axial distance, producing a longer high-speed swirling core in the draft tube. A recirculation region in the junction of the conical diffuser and the straight pipe section is also captured by closed contours of $\psi$. 

In the limit of a viscous-dominated, fully developed, axisymmetric pipe flow, with no radial or azimuthal velocity, the stationary Navier--Stokes equations reduce to the classical Hagen-Poiseuille solution. This would be the ultimate profile at the outlet of the computation domain if its length tended to infinity. 

\subsubsection*{Stability analysis}

Identification of the steady base flow solution provides a fixed point for the linear stability analysis. 
The objective is to determine for which Reynolds number a small perturbation becomes unstable. This critical Reynolds number is associated with the onset of a rotating helical structure, referred to as a vortex rope. The mode $m=1$ is of particular interest because it corresponds to a single
helical perturbation, which has been shown by \citet{Gesla2026Vortex} to be the
dominant mode over the parameter range considered in this study.

The eigenvalue
problem was solved using a shift-invert strategy with the complex shift value
\(\lambda_s=-1.25\,i\), chosen close to the expected frequency of the
helical mode. Two eigensolver implementations were used. First
computations were performed with the serial ARPACK interface
available in \textsc{FreeFem++}. Once the numerical procedure had been
validated, the larger parametric campaigns were transferred to
PETSc/SLEPc and run in parallel. For each parameter value, the eigenvalue associated with the helical
branch is written
\begin{equation}
    \lambda_h=\sigma+i\omega,
\end{equation}
where \(\sigma=\Re(\lambda_h)\) is the growth rate and
\(\omega=\Im(\lambda_h)\) is the angular frequency. A mode is linearly
stable when \(\sigma<0\) and unstable when \(\sigma>0\).

The numerical procedure was first applied to the reference geometry
using the mesh parameter \(n=30\), corresponding to \(43\,156\)
triangles. The purpose of this calculation was to reproduce the
instability threshold of the reference configuration before extending
the analysis to geometrical and operating-point variations.

\begin{figure}
\includegraphics[width=\linewidth]{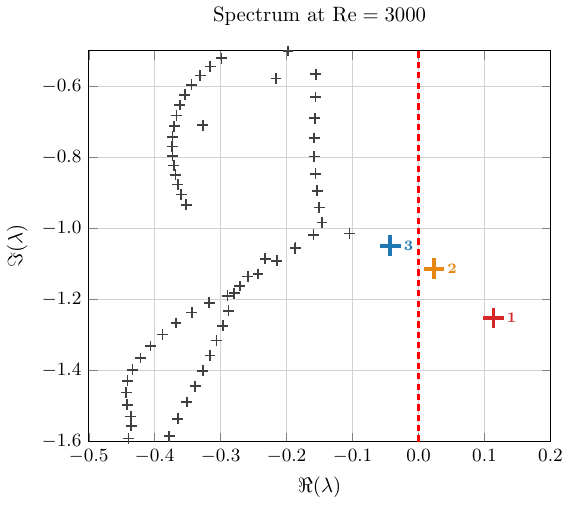}
\caption{Spectrum of the linearised Navier--Stokes operator for the leading $m=1$ eigenmodes at
    $\mathrm{Re}=3000$.
    The three eigenvalues with the largest growth rates are highlighted
    and numbered in decreasing order of $\sigma=\Re(\lambda)$. The coloured numbers identify the corresponding eigenvectors shown in figure 
\ref{fig:spectrum_dominant_mode}    
    :
    $\lambda_1=0.11-1.25\,\mathrm{i}$,
    $\lambda_2=0.02-1.11\,\mathrm{i}$, and
    $\lambda_3=-0.04-1.05\,\mathrm{i}$, respectively.   }
    \label{fig:spec}
\end{figure}

\begin{figure*}
\includegraphics[width=\linewidth]{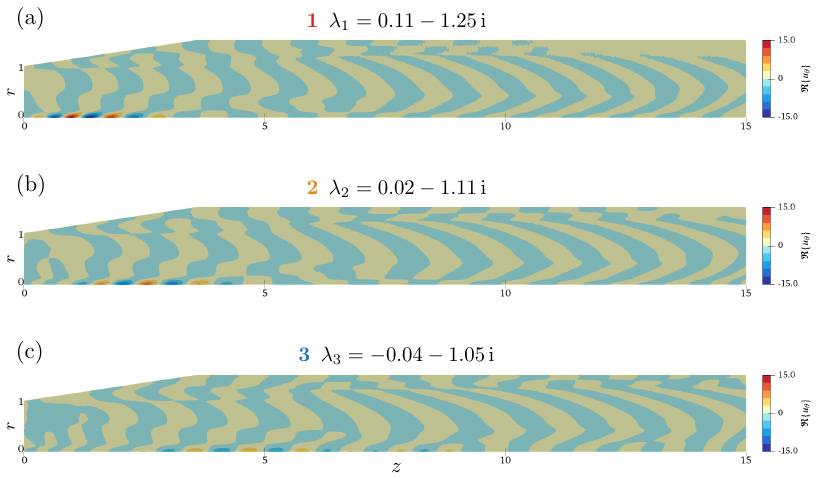}
\caption{Real part of the azimuthal eigenvector velocity $\Re(\widehat{u}_\theta)$ for the three leading $m=1$ eigenmodes at $\mathrm{Re}=3000$. Note the Neumann condition for the azimuthal velocity at the axis as required for the eigenmode eq. \eqref{eq:bcevp} when $m$ is odd. }
    \label{fig:spectrum_dominant_mode}
\end{figure*}

The spectrum of the linearised Navier-Stokes operator \eqref{genevp} is plotted in figure \ref{fig:spec}. For $Re=3000$ the leading eigenmodes are oscillatory $m=1$ single helix modes. At $Re=3000$ the dominant eigenvalue has a positive growth rate, meaning that the base flow is linearly unstable. Since the eigenmode is complex, the field displayed corresponds to one given phase of the oscillation. We chose to represent the real part of the azimuthal perturbation to observe the $m=1$ mode : $\Re\left(\widehat{u}_\theta\right)$ in figure~\ref{fig:spectrum_dominant_mode}. In the two-dimensional meridional representation, only the $(r,z)$ structure of the complex eigenmode is displayed. The plotted field should not be interpreted as the fully developed vortex rope itself, but as its linear precursor. Since the growth rate is positive at $Re=3000$, this perturbation grows exponentially in time and indicates that the stationary axisymmetric base flow is linearly unstable. The spatial alternation of positive and negative regions in $\Re(\widehat{u}_\theta)$ reflects the oscillatory nature of the helical mode. Three leading modes are characterised by similar oscillatory structure with the largest amplitude of the mode located upstream (close to $z=0$) for the most unstable mode.

Analysis of the direct modes can be further extended by computing the adjoint modes for the same base flow. For the eigenproblems as in eq. \eqref{genevp} an adjoint problem is given by 
\begin{equation}
 \bm A^H \bm{\hat{q}}^\dagger = \lambda^* \bm B^H \bm{\hat{q}}^\dagger,
\end{equation}
for the same set of conjugated eigenvalues $\lambda^*$ and adjoint vectors $\bm{\hat{q}}^\dagger$. This problem is equivalent to a standard generalised eigenvalue problem for the Hermitian transpose (conjugate transpose) of the Jacobian matrix $\bm A$ and mass matrix $\bm B$. The mass matrix $\bm B$ is real, in general symmetric and encodes the elements sizes. The scalar product is naturally defined as $<\bm a,\bm b>=\bm a^H\bm B \bm b$ and is the discretised version of $<a,b>=\int a^*b\,rdrdz$. This formulation of the adjoint problem ensures biorthogonality of the adjoint and direct modes (i.e. $<\bm{\hat{q}}_i,\bm{\hat{q}}^\dagger_j>=\delta_{ij}$ where $\delta_{ij}$ is the Kronecker delta) up to machine precision and is usually referred to as adjoint of the discrete equations in contrast to the discretised adjoint operator which would yield an adjoint basis not exactly biorthogonal to the direct basis for a finite computational grid.  

\begin{figure}
\raggedright
a)
\includegraphics[width=\linewidth]{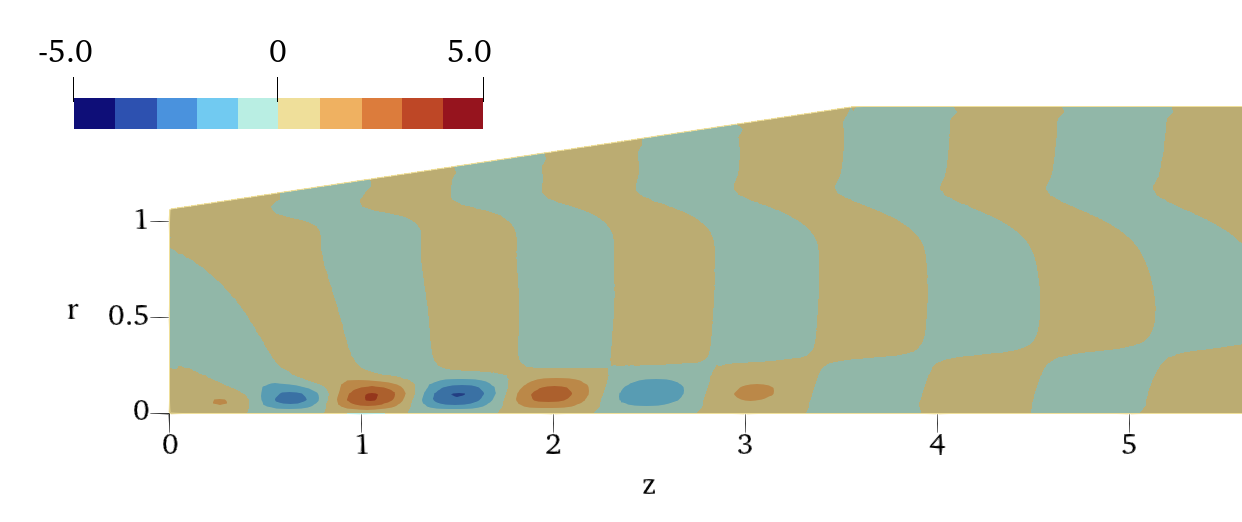}
b)
\includegraphics[width=\linewidth]{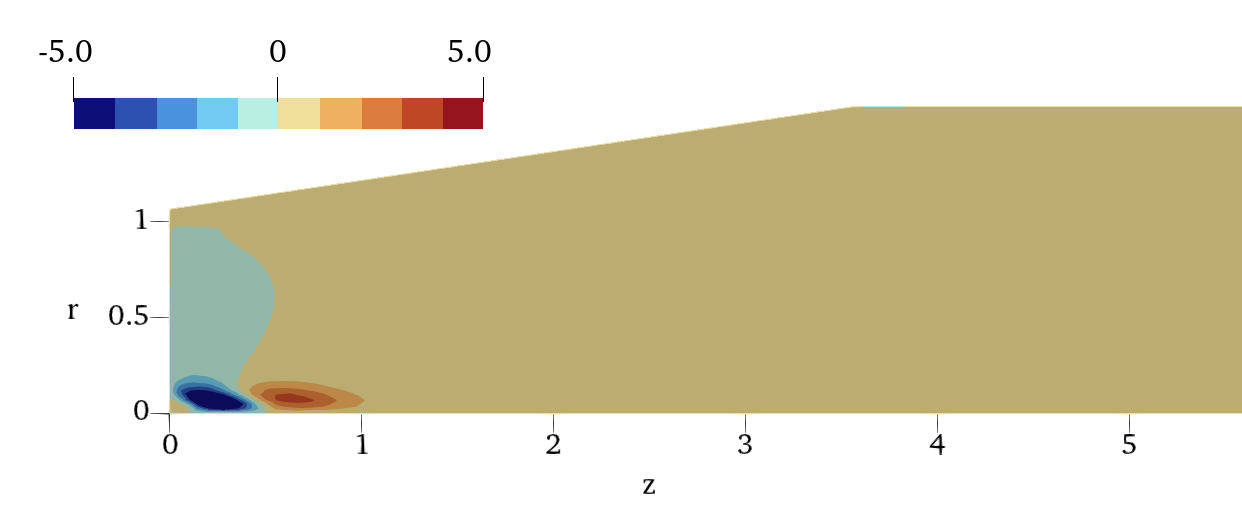}
c)
\includegraphics[width=\linewidth]{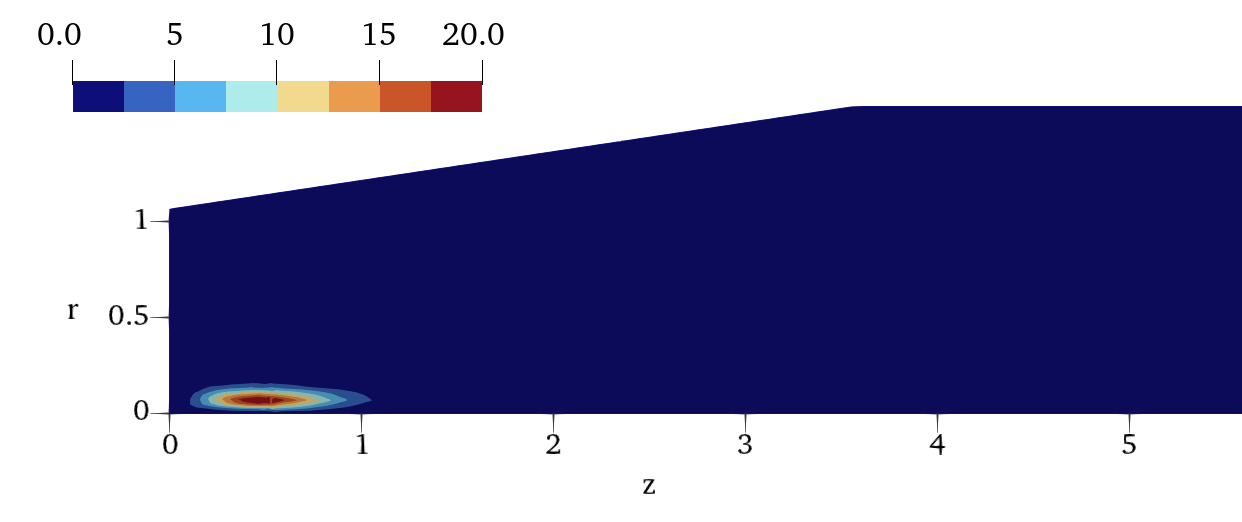}
\caption{Axial velocity component of the direct (a) and adjoint (b) eigenvectors for the most unstable mode at $Re=3000$. Real part of the direct and adjoint eigenvectors is plotted with the same normalisation for both $<\bm{\hat{q}},\bm{\hat{q}}>=<\bm{\hat{q}}^\dagger,\bm{\hat{q}}^\dagger>=1$. Azimuthal component of the same eigenvector is shown in figure \ref{fig:spectrum_dominant_mode}a. In panel (c) the wavemaker region is plotted defined by $|u_z|\cdot|u_z^\dagger|$ where $|\cdot|$ is the real amplitude of the complex field.}
\label{fig:diradj}
\end{figure}

The adjoint mode measures the receptivity to forcing \citep{Chomaz2005}. In particular,
the adjoint modes are the optimal forcing form for the response of the linearised system corresponding to the direct mode. For a linear forced system (which is stable in the absence of forcing)
\begin{equation}
\frac{\partial \bm q }{\partial t}=\bm A \bm q +\bm f
\end{equation}
the amplitude of the saturated response $\bm q\propto<\bm{\hat{q}}^\dagger,\bm f>$. Due to the biorthogonality, the only component of $\bm f$ which does not vanish upon the scalar product with the adjoint is the one aligned with the direct mode. For a fixed norm of forcing the largest component along the direct mode is obtained by taking $\bm f=\bm{\hat{q}}^\dagger$ (i.e. the forcing along the adjoint eigenvector maximises the saturated response). The adjoint vector is compared with the direct counterpart in figure \ref{fig:diradj}. As expected for a non-normal system, the spatial support of these vectors is separated: the adjoint mode is localised upstream of the direct mode, next to the inlet on the axis. The biggest sensitivity to the forcing is located upstream of the eigenvector, so it is expected that any change of the inlet boundary condition or the cone geometry will have a strong effect on the stability properties. On the other hand, the effects associated to the finite length of the computational domain or the exact form of the boundary condition at the outlet should have minimal influence on the stability. An additional visualisation of the interaction of the direct and adjoint vector is shown with a \textit{wavemaker} region 
\citep{giannetti2007structural,marquet2008sensitivity} in the same figure. 

Upon the decrease of the $Re$, it is found that the real part of the tracked \(m=1\) eigenvalue changes sign between
\(\mathrm{Re}=2340\) and \(\mathrm{Re}=2350\). This indicates a
transition from a linearly stable base flow to a linearly unstable one.
Below the threshold, \(\sigma<0\) and the perturbation decays, whereas
above the threshold, \(\sigma>0\) and it grows exponentially.
A local estimate of the critical Reynolds number is obtained by linear interpolation between the two closest points surrounding $\sigma=0$:
\begin{equation} \label{eq:secant}
\mathrm{Re}_c
=
\mathrm{Re}_1
-
\sigma_1
\frac{\mathrm{Re}_2-\mathrm{Re}_1}
{\sigma_2-\sigma_1}.
\end{equation}

\begin{figure}
\includegraphics[width=\linewidth]{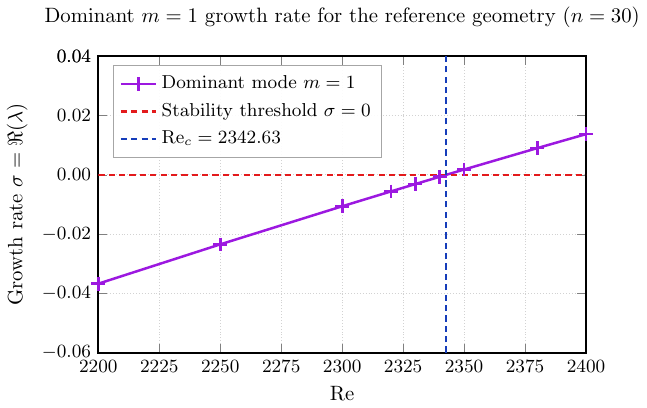}
\caption{Growth rate $\sigma=\Re(\lambda)$ of the dominant $m=1$ mode as a function of the Reynolds number for the reference geometry. The purple curve with cross markers represents the computed dominant eigenvalue branch.}
\label{fig:growthRE}
\end{figure}

For the mesh resolution $n=30$, the two closest computed points are
\begin{equation*}
(\mathrm{Re}_1,\sigma_1)
=
\left(
2340,
-6.4353\times10^{-4}
\right),
\end{equation*}
\begin{equation*}
(\mathrm{Re}_2,\sigma_2)
=
\left(
2350,
1.8009\times10^{-3}
\right).
\end{equation*}
The resulting estimate is
\begin{equation} \label{eq:rec1}
\mathrm{Re}_c
\simeq
2342.63.
\end{equation}
in agreement with \cite{Gesla2026Vortex}. Evolution of the growth rate of the leading eigenvalue as a function of $Re$ is plotted in figure \ref{fig:growthRE}. Systematic search for $Re_c$ consists in computing the spectrum at $Re$ incremented by fixed value (either 50 or 10 close to $\sigma=0$) and then performing the secant step, as in eq. \eqref{eq:secant}. Subsequent secant steps could be performed to obtain the $Re$ at which the growth rate is null up to numerical precision but, as the $Re_c$ so estimated is already precise enough to capture the general trend, we chose to stop at the first secant step.

\section{Geometry variation - $\gamma$}
The first geometrical extension with respect to the parameters listed in  figure \ref{fig:reference_domain} consisted in varying the opening angle
$\gamma$ while keeping the inlet radius $R_1$, the cone length $L_1$ and the
total domain length $L_2$ fixed. The outlet radius of the cone is therefore
given by
\begin{equation}
R_2(\gamma)=R_1+L_1\tan\gamma.
\end{equation}
The reference configuration corresponds to
\begin{equation}
R_1=1.063,
\quad
L_1=3.58,
\quad
R_2=1.60,
\quad
\gamma=8.5^\circ.
\end{equation}

The working hypothesis is that changing the cone opening angle modifies the
adverse axial pressure gradient within the diffuser. Since this pressure
gradient influences the development of the base flow, the opening angle is
expected to affect the stability characteristics of the flow. In particular, it was observed experimentally \citep{sarpkaya1974effect} that imposing the adverse pressure gradient by a divergent conical section can promote the breakdown and, in some cases, lead to flow detachments from the solid wall. It is natural therefore to study small departures from the reference geometry and their effect on the breakdown scenario. 

The opening-angle study was performed to determine how the dominant \(m=1\) branch varies with the cone opening angle and
to identify the interval in which the flow is closest to instability.
This sweep through the cone openings $\gamma$ revealed a non-monotonic dependence on
\(\gamma\) and allowed for the estimate of the critical curve and of its minimum.

\begin{figure}
\includegraphics[width=\linewidth]{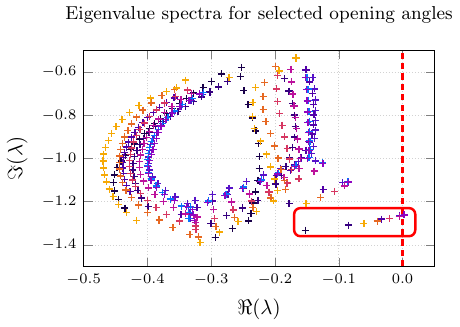}
\caption{ Eigenvalue spectra of the \(m=1\) mode at
    \(\mathrm{Re}=2336\) \(n=35\) for selected cone opening angles.
Subset of eigenvalues close to the critical for the integer opening
    angles between \(4^\circ\) and \(12^\circ\), together with
    \(\gamma=7.85^\circ\).
    }
    \label{fig-spec2336}
\end{figure}

\begin{figure}
\includegraphics[width=\linewidth]{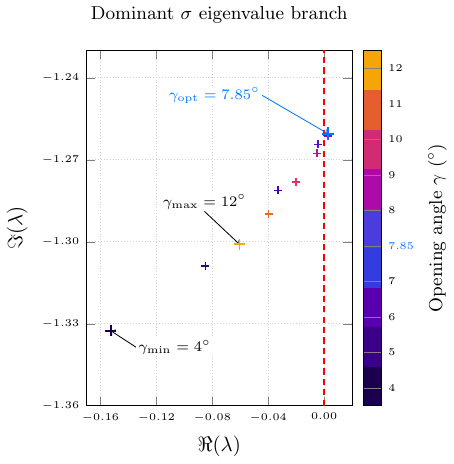}
\caption{Enlargement of the branch near the instability threshold
    highlighted by the red rectangle in figure \ref{fig-spec2336}. The opening angles \(\gamma_{\min}=4^\circ\),
    \(\gamma_{\max}=12^\circ\), and
    \(\gamma_{\mathrm{opt}}=7.85^\circ\) are annotated.}
    \label{fig:specEnlarged}
\end{figure}

\begin{figure}
\includegraphics[width=\linewidth]{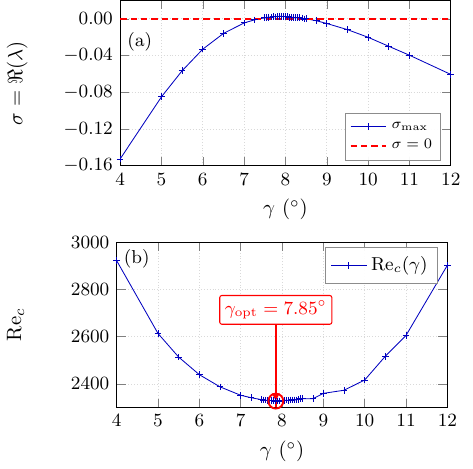}
\caption{Influence of the cone opening angle on the
stability of the \(m=1\) mode.
Panel \textnormal{(a)} 
 shows the maximum
growth rate \(\sigma_{\max}\) 
for mesh resolution \(n=35\) 
at
\(\mathrm{Re}=2336\).
Panel 
\textnormal{(b)}
 shows the corresponding
critical Reynolds number \(\mathrm{Re}_{c}\) as a function of
\(\gamma\).
The minimum critical Reynolds number is
obtained at the optimal opening angle
\(\gamma_{\mathrm{opt}}=7.85^\circ\). }
    \label{fig:Rec_gamma_n35}

\end{figure}

Evolution of the spectrum at $Re$ close to the critical value reported in eq. \eqref{eq:rec1} is presented in figure \ref{fig-spec2336} for $\gamma\in[4^\circ,12^\circ]$. The full spectra contain many strongly damped modes that are not sensitive enough to the opening angle to become unstable. The qualitative change of character of the leading eigenvalue is however captured. For a subinterval of the investigated $\gamma$ the leading eigenvalue can become unstable. This information is concentrated in the branch
located close to the imaginary axis, highlighted by the red rectangle in figure \ref{fig-spec2336}. An additional enlargement of this region of the complex plane is presented in figure \ref{fig:specEnlarged}. 
The eigenvalues lying on this branch first move towards
$\sigma=0$ as $\gamma$ increases, then move back into the stable half-plane.
A fixed-$Re$ scan therefore predicts an intermediate angle at which the
growth rate is maximal. A sweep through $\gamma$ refined to $\Delta\gamma=0.05$ around the value of the detected maximum $\sigma$ is presented in figure \ref{fig:Rec_gamma_n35}a. It is noted that the growth rate varies smoothly as a function of $\gamma$ and attains a maximum value at $\gamma\approx7.85^\circ$, a value not far from the $\gamma=8.5^\circ$ of the reference geometry. 

At each angle $\gamma$, the critical Reynolds number can be determined similarly to \eqref{eq:secant}, provided that the stability is assessed at two values $Re$ lying in the vicinity of the criticality, for example one stable $Re_s$ and one unstable $Re_u$. For these two data points
\begin{equation}
    \sigma(\mathrm{Re}_{s},\gamma)<0,
    \qquad
    \sigma(\mathrm{Re}_{u},\gamma)>0,
\end{equation}
the local secant estimate 
\begin{equation}
    \mathrm{Re}_{c}(\gamma)
    =
    \mathrm{Re}_{s}
    -
    \sigma_{s}
    \frac{
        \mathrm{Re}_{u}-\mathrm{Re}_{s}
    }{
        \sigma_{u}-\sigma_{s}
    }
\end{equation}
is used to compute the approximate $Re_c$. This data is plotted in figure \ref{fig:Rec_gamma_n35}b. Similarly to figure \ref{fig:Rec_gamma_n35}a, an extremum is attained at 
\begin{equation}
\gamma_{\mathrm{opt}}\simeq7.85^\circ, \quad Re_c=2326.82.
\end{equation}
This value should not be interpreted as a universal optimum of draft tubes:
it depends on the inlet profile, the no-slip condition, the outlet treatment,
the total domain length and above all the model, which is laminar here. It is nevertheless a robust result within the present numerical configuration.

\begin{figure*}
\includegraphics[width=\linewidth]{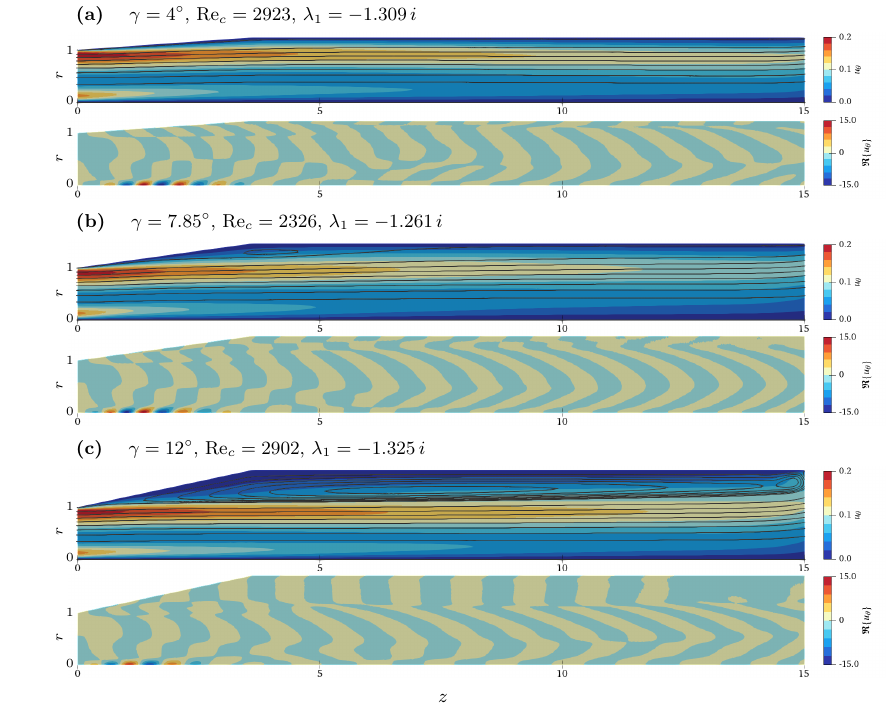}
\caption{Azimuthal velocity and streamlines, together with the
    corresponding real part of the azimuthal velocity of the dominant $m=1$ eigenvector, evaluated at the
    critical Reynolds number for three representative cone opening
    angles:
    \textnormal{(a)} $\gamma=4^\circ$,
    $\mathrm{Re}_{c}=2923$ and
    $\lambda_{1}=-1.309\,i$;
    \textnormal{(b)} $\gamma=7.85^\circ$,
    $\mathrm{Re}_{c}=2326$ and
    $\lambda_{1}=-1.261\,i$; and
    \textnormal{(c)} $\gamma=12^\circ$,
    $\mathrm{Re}_{c}=2902$ and
    $\lambda_{1}=-1.325\,i$.
    For each configuration, the base flow is displayed above the
    corresponding dominant eigenvector. The same field component and colour scale are used for all three
    eigenvectors.}
    \label{fig:gammabfs}
\end{figure*}

The base flow fields and the corresponding leading eigenvector are presented in figure \ref{fig:gammabfs} for the $\gamma$ corresponding to the limits of the interval $[4^\circ,12^\circ]$ and to the minimal $Re_c$. All three eigenvectors are characterised by a similar oscillatory structure localised at the axis, reminiscent of the leading eigenvector in the reference geometry (figure \ref{fig:spectrum_dominant_mode}a). Qualitative differences are however noted concerning the base flow field. At $\gamma=4^\circ$ no recirculation region in the diffuser-pipe junction is present. At $\gamma=7.85^\circ$ the recirculation region spans a portion of the domain and at $\gamma=12^\circ$ the recirculation region extends over the whole domain length touching the outlet. Consequences of a large recirculation bubble for the validity of the numerical model are postponed until section \ref{sec:largegam}. At this stage it is observed that the presence of the recirculation bubble can impact the mechanism of stability. This perspective is developed below. 
\subsubsection*{Role of the adverse pressure gradient}
An adverse pressure gradient is generally associated to the deceleration of the flow. This perspective is exact in the case of steady flow of the inviscid incompressible fluid for which the Bernoulli equation is valid. However, even in the viscous fluid flow, certain analogies correlating the flow velocity and the static pressure can be retained.  

Starting from figure \ref{fig:gammabfs}, it is observed that the portion of the cylindrical domain bordered by the streamlines $\psi=0$ and $\psi_w=\int
U_{z,\text{inlet}} r dr\approx0.162$ depends on the geometrical configuration considered, characterised by the cone opening angle $\gamma$. As the flux in the region bordered by two streamlines has to remain constant due to the mass conservation, whenever the radial distance between $\psi=0$ and $\psi_w$ is large, the flow will have to slow down on average in this region. There will be therefore a competition between two phenomena present. On one hand larger $\gamma$ will force the flow to slow down as long as it remains attached to the solid wall. On the other hand, increasing $\gamma$ too much will cause the appearance of a detachment zone - a recirculation bubble. If an effective flow cross section could be defined as the cross section in $(r,\theta)$ plane bordered by $\psi_w$, this cross section will depend non-trivially on the choice of $\gamma$ and $Re$. Moreover, when this cross section is maximal, the adverse pressure gradient, connected to the decrease of the flow velocity, will also be maximal. As the adverse pressure gradient is known to be related to promoting the breakdown, the maximal effective flow cross section will also correspond to the most unstable geometrical configuration - the one for which the $Re_c$ is minimal.
The above scenario aligns well with the observation made concerning figure \ref{fig:gammabfs}. At $\gamma=7.85^\circ$ optimal conditions for slowing down the flow are met: the cone is opened enough to decelerate the flow and the recirculation bubble is not yet large enough to nullify the effect of cone opening. In this sense the cases $\gamma=4^\circ$ and $\gamma=12^\circ$ are similar, the effective flow cross section is comparable, in one case caused by small $\gamma$ in the other by a large recirculation bubble. This leads to the similar $Re_c$ and the similar frequency of the unstable mode. 

\begin{figure}
\includegraphics[width=\linewidth]{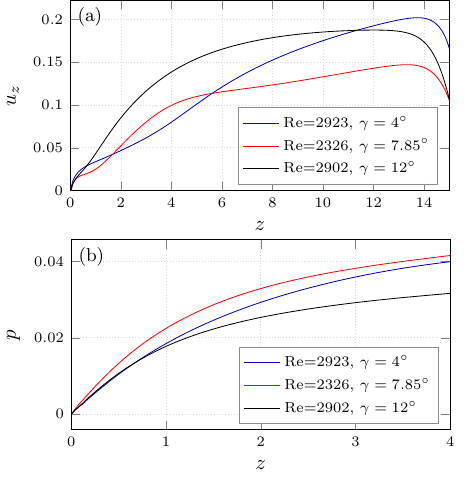}
\caption{Axial velocity (a) and pressure (b) extracted at the axis for the base fields corresponding to figure \ref{fig:gammabfs}. Strongest deceleration of the flow is connected to the strongest adverse pressure gradient.}
\label{fig:uzp}
\end{figure}

The correlation of the deceleration of velocity to the pressure increase is illustrated in the figure \ref{fig:uzp}. The axial velocity of the base flow is plotted  as a function of axial coordinate at the axis (the radial and azimuthal component are null due to the boundary condition). In figure \ref{fig:uzp}a the strongest velocity deficit is marked for $\gamma=7.85^\circ$. At the same time the same configuration is characterised by the strongest axial pressure gradient in figure \ref{fig:uzp}b. Even though the deceleration/adverse pressure gradient regions are the most pronounced in the most unstable flow configuration this do not necessarily cause the instability. These phenomena are connected and they are simultaneously present, but their correlation does not imply causation.

\begin{figure}
\includegraphics[width=\linewidth]{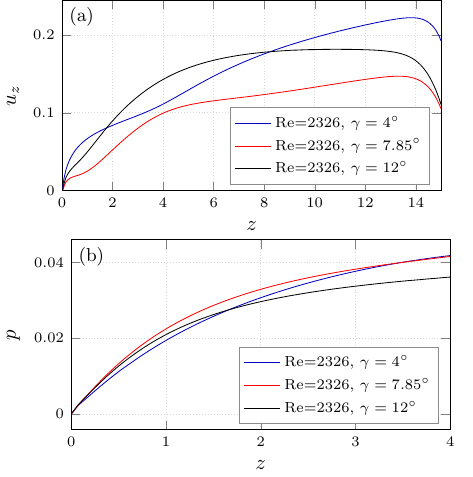}
\caption{Similar as figure \ref{fig:uzp} but for the same $Re=2326$ for each cone opening angle $\gamma$. }
\label{fig:uzp2}
\end{figure}

It could be argued that the influence of $Re$ was neglected in this interpretations. However, similar observation is made for these cone geometries at constant $Re=2326$ for the data plotted in figure \ref{fig:uzp2}. Strongest adverse pressure gradient is corresponding to the strongest axial velocity deficit. This argument would hold fully only in the inviscid case  but even in the present situation for a viscous profile the argument holds qualitatively. 

It is observed that the optimal value $\gamma=7.85^\circ$ (figure \ref{fig:Rec_gamma_n35}) of the cone opening lies close to the reference geometry $\gamma=8.5^\circ$. This can be expected considering the fact that the draft tubes are designed for turbulent flow pressure recovery through the deceleration the flow exiting the runner. This deceleration is maximal when the diffuser is divergent but not to the point of causing the flow to separate. Unfortunately, the same configuration that maximises the flow deceleration is also the most prone to the vortex breakdown phenomenon. This poses a real engineering challenge if the robust operation in the part-load regime is one of the optimisation criteria.

\subsection{Larger opening angles $\gamma$} \label{sec:largegam}

Large recirculation regions, as seen in figure \ref{fig:gammabfs}c lead to the problematic interpretation of the resulting field. It is usually assumed that all the results shown are length invariant, that is the outlet is far enough downstream not to interfere with the rope formation which takes place in the diffuser section of the pipe. This can be safely assumed for the configurations shown in the panels a,b of the same figure but not any more for the panel c.  To circumvent this problem the domain could have been made longer to accommodate for growing recirculation bubble. If however it is desirable to keep the recirculation bubble size moderate and the geometry length constant, the decrease of $Re$ will promote reattachment. Naturally, it will also influence the stability properties of the flow. Therefore, in the current section a map of stability in a section of two parameter space $(Re,\gamma)$ is explored.  

\begin{figure}
\includegraphics[width=\linewidth]{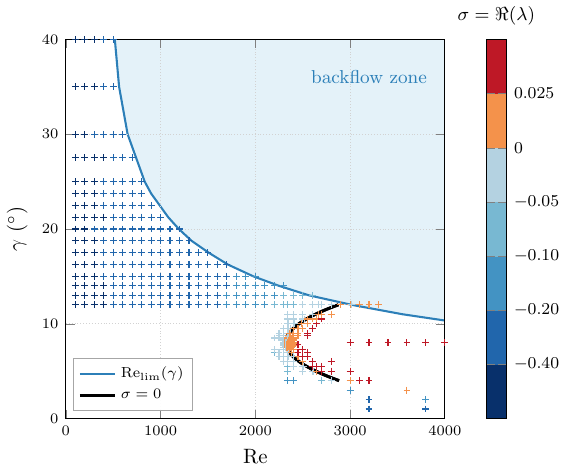}
\caption{ Growth-rate map
    \(\sigma=\Re(\lambda)\) of the dominant \(m=1\) mode
    in the \((\mathrm{Re},\gamma)\) plane.
    The crosses indicate the computed configurations and the
    colours identify seven discrete growth-rate intervals.
    The black curve represents the quadratic interpolation of the
    instability condition \(\sigma=0\) over
    \(4^\circ\leq\gamma\leq12^\circ\).
    The blue curve represents the limiting Reynolds number
    \(\mathrm{Re}_{\mathrm{lim}}(\gamma)\), above which the
    outlet-backflow criterion \eqref{eq:nogo_criterion} is satisfied.}
    \label{fig:sigma_map_opening_angle}
\end{figure}

The one-dimensional curve \(Re_c(\gamma)\) (figure \ref{fig:Rec_gamma_n35}b) describes the instability
threshold only over a limited range of opening angles. To investigate
the behaviour farther from the instability condition, the study was extended
to the two-parameter relation
\begin{equation}
    \sigma=\sigma(Re,\gamma).
\end{equation}

This relation is represented as a two-dimensional map in the
\((Re,\gamma)\) plane.
The instability boundary is defined by
\begin{equation}
    \sigma(Re,\gamma)=0.
\end{equation}

The map has two main objectives:
\begin{enumerate}
    \item identify the stable and unstable regions of the dominant
    \(m=1\) mode;
    \item determine the region in which the computed stability
    properties remain physically interpretable with the present
    truncated-domain formulation.
\end{enumerate}

For each pair \((Re,\gamma)\), the axisymmetric mesh and stationary
base flow were first computed. Newton iterations were combined with
continuation from a neighbouring Reynolds number whenever possible. After convergence of the base flow, the outlet axial velocity was
evaluated and the \(m=1\) eigenvalue problem was solved near the target
frequency. The selected growth rate, angular frequency and eigenvector
were then stored automatically. The resulting growth rate as a function of \((Re,\gamma)\) pairs is plotted in figure \ref{fig:sigma_map_opening_angle} using seven discrete colour intervals for the growth rate. 

The heatmap calculations were performed with the intermediate mesh
resolution \(n=30\), chosen as a compromise between computational cost
and the mesh-convergence results discussed in the appendix \ref{app:mc}. This resolution
is appropriate for identifying global trends over the large number of
configurations considered here.

Within the admissible region of
figure~\ref{fig:sigma_map_opening_angle}, the unstable domain forms a
roughly parabolic region centred around opening angles close to the
reference geometry. This behaviour is the two-dimensional counterpart
of the minimum previously observed in \(Re_c(\gamma)\).

For approximately
\[
    4^\circ \lesssim \gamma \lesssim 12^\circ,
\]
increasing the Reynolds number crosses the instability curve and
destabilizes the \(m=1\) mode. At larger opening angles, however, the
range of Reynolds numbers that can be interpreted with the present
outlet treatment becomes progressively smaller. The limiting boundary
shown in blue is associated with the development of outlet backflow and
is examined in the following section.

For sufficiently large opening angles, the recirculation region may
extend far enough downstream to interact with the numerical outlet. To
detect this situation, the minimum axial velocity along the outlet is
defined as
\begin{equation}
    U_{z,\min}^{out}
    =
    \min_{0\leq r\leq R_2} U_z(z=L_2,r).
\end{equation}

A negative value indicates that part of the flow crosses the outlet in
the upstream direction. In practice, the criterion
\begin{equation} 
    U_{z,\min}^{out}<-0.02
    \label{eq:nogo_criterion}
\end{equation}
was used to define the backflow region. The value \(-0.02\) is an
empirical numerical threshold introduced to detect the approach of
significant reversed flow before it becomes strongly established at
the downstream boundary.

The flow configurations lying on the backflow boundary plotted in figure \ref{fig:sigma_map_opening_angle} are characterised by a large recirculation bubble, similar to the panel c of figure \ref{fig:gammabfs}. The backflow boundary spans the configurations from moderately open cones
at relatively high Reynolds number to very open cones at much lower
Reynolds number. As it is desirable in this work to keep the size of the recirculation region limited to only a part of the domain we chose to analyse the configurations lying only outside the backflow region, so that the flow is only exiting the domain at the outlet. The stationary solution may then become
sensitive to the truncation of the domain, and the computed global
eigenmodes may localize artificially near the outlet.
The corresponding configurations are therefore not interpreted as physically stable or unstable within the present model. They are
classified as belonging to the backflow region, where the chosen
truncated-domain formulation and outlet boundary condition are no
longer appropriate for the intended stability analysis. This
restriction explains the shaded region of
Figure~\ref{fig:sigma_map_opening_angle}. This condition is also important for the time integrations performed later on as it is known that the back flow at the outlet boundary leads to numerical instability if no special treatment (like a Dong condition \citep{DONG201483} or some kind of limiter) is present. 


Examination of the figure \ref{fig:sigma_map_opening_angle} reveals that the only $m=1$ unstable region identified within the restrictions described above is the region in the vicinity of $(Re,\gamma)=(2326,7.85^\circ)$ documented in figure \ref{fig:Rec_gamma_n35}. 
Increasing the opening angle $\gamma$ to values as high as $40^\circ$ did not yield any additional unstable modes but the backflow on the outlet is retrieved for much lower $Re$ as $\gamma$ increases. In order to additionally validate the linear stability results a time integration is performed at $(Re,\gamma)=(500,20^\circ)$ with the methodology similar to the one described in section \ref{sec:of}. The field relaxes to the steady solution after an initial transient and no unstable modes are present in the 3D time integration which aligns with the stability prediction in figure \ref{fig:sigma_map_opening_angle}.

\subsubsection*{Auxiliary investigation of the \texorpdfstring{$m=2$}{m=2} mode}

The stability to the azimuthal mode $m=2$ was tested around the most unstable $m=1$
configuration. No positive growth rate was found over the explored Reynolds
range $Re\in[2000,3500]$ and within the searched spectral window (40 eigenvalues searched with ARPACK close to 10 shifts equally distributed for $\omega \in [-1.5;1.5]$ with the shift-invert method). This result shows the predominance of the single-helical mode for the present inlet profile, even if it remains a result restricted to the tested parameter and frequency ranges. 
\section{Geometry variation - $\gamma-L_1$}
Variation of the diffuser opening angle has revealed the presence of the minimum critical $Re$ - a configuration which is the most susceptible to the $m=1$ vortex breakdown. An extension of the variability of the geometrical parameters defining the flow domain is to vary the cone opening angle $\gamma$ and the diffuser length $L_1$ (until this point kept constant) simultaneously. This 2D parameter space stability investigation is described below.
\begin{figure}
\includegraphics[width=\linewidth]{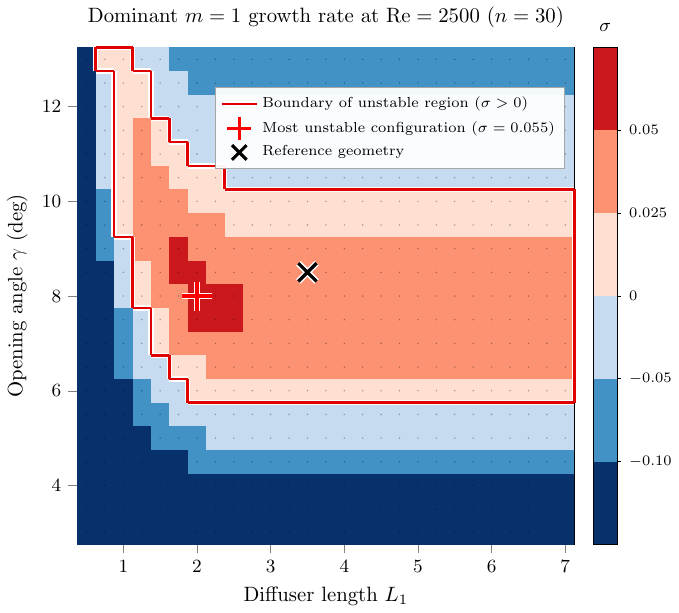}
\caption{Dominant \(m=1\) growth-rate map at
    \(\mathrm{Re}=2500\) as a function of diffuser length
    \(L_1\) and opening angle \(\gamma\). The red contour
    delimits the unstable region \(\sigma>0\).}
    \label{fig:2dparmap}
\end{figure}

\subsection{Motivation and geometrical definition}

Changing $\gamma$ while fixing $L_1$ modifies also  the outlet radius. To distinguish the influence of the cone length from the
influence of its angle, a second geometrical parameter was introduced. Each
configuration is defined by the pair $(L_1,\gamma)$ or equivalently $(L_1,R_2)$
\begin{equation}
R_2(L_1,\gamma)
=
R_1+L_1\tan\gamma.
\label{eq:R2_L1_gamma}
\end{equation}

The discretised parameter space spans
\begin{equation}
L_1\in[0.50,7.00]
\quad\text{with}\quad
\Delta L_1=0.25,
\end{equation}
and
\begin{equation}
\gamma\in[3^\circ,13^\circ]
\quad\text{with}\quad
\Delta\gamma=0.5^\circ,
\end{equation}
for a total of
\begin{equation}
27\times21=567
\end{equation}
geometries.


\subsection{Fixed-Reynolds stability map}

An exploration of the geometrical parameter space was performed at $Re=2500$ which is close to the instability threshold of the reference geometry. For
each configuration, the dominant growth rate of the helical mode $m=1$ was
computed. The results are represented in the $(L_1,\gamma)$ plane in figure \ref{fig:2dparmap}. It reveals a broad unstable region bounded by
the instability condition $\sigma=0$. This figure shows that the growth rate does not vary
monotonically with the diffuser length or the opening angle alone. At
$Re=2500$, the largest computed growth rate is
\begin{equation}
    \sigma_{\max}\simeq 5.46\times10^{-2},
\end{equation}
and is obtained for
\begin{equation}
    L_1=2,
    \qquad
    \gamma=8.0^\circ.
\end{equation}

This corresponds to approximately $R_2=1.344$. It therefore
constitutes the most amplified configuration of the investigated parameter
space at the selected Reynolds number.


The fixed-Reynolds maps identify the configuration with the largest
amplification rate at \(\mathrm{Re}=2500\), but maximizing
\(\sigma\) at one Reynolds number is not equivalent to minimizing the
critical Reynolds number.

A dedicated continuation in Reynolds number was therefore performed
for the most amplified configuration identified by the map,
\(L_1=2\) and \(\gamma=8^\circ\).
The corresponding neutrally stable state is attained for \(\mathrm{Re}=2303\) and frequency of the mode $\omega=-1.25721$, with the mode shape similar to figure~\ref{fig:spectrum_dominant_mode}a. This confirms
that this geometry becomes unstable at a lower Reynolds number than the
reference geometry.

However, an equivalent critical-Reynolds continuation was not performed
for every geometry of the two-parameter map as this would imply an intensive computational campaign. It can be assumed that the global minimal $Re_c$ would lie in the vicinity of this state as the minimal $Re_c$ and maximal $\sigma$ were well aligned in figure \ref{fig:Rec_gamma_n35}. The present result
therefore identifies a particularly unstable configuration, even if it does
not strictly establish the global minimum of
\(\mathrm{Re}_c(L_1,\gamma)\) over the complete parameter space.

\section{Inflow rate variation} \label{sec:of}
Until this point, the inlet profile corresponding to
$0.92$BEP, the resulting base flow and its stability were analysed. This operating condition corresponds to a partial-load operating point at which residual swirl and vortex
rope activity are expected. As the operating point approaches the best-efficiency point, the discharge increases and the flow leaves the runner with a lower residual tangential velocity. The inlet profile at $0.98$BEP is therefore known to exhibit weaker swirl than that at $0.92$BEP. This can be directly observed in figure \ref{fig:inlet_profiles} - 0.98BEP profile corresponds to higher discharge through the turbine so the integral of axial velocity is larger in this case than for 0.92BEP. The azimuthal component of velocity is also higher for a considerable portion of the domain for 0.92BEP. Since the residual swirl and axial discharge deficit contribute to the development of the
helical instability, the $0.98$BEP profile may be expected to be more stable,
although this trend must be verified by the stability analysis.
\subsection{Interpolation of the fitted inlet parameters}

To study this change continuously, an operating-point parameter $\alpha$ was
introduced. The reference values are based on the experimental study of \cite{susan2006analysis} :
\begin{equation}
\alpha=0
\quad\Longleftrightarrow\quad
0.92\mathrm{BEP},
\end{equation}
and
\begin{equation}
\alpha=1
\quad\Longleftrightarrow\quad
0.98\mathrm{BEP}.
\end{equation}
Negative values are used to explore operating conditions farther from BEP.
In particular, $\alpha=-0.4$ was used as an exploratory representation of a
condition close to $0.896$BEP. This correspondence results from an extrapolation and is approximate, as no experimental data is present for this parameter in \cite{susan2006analysis}. As the lowest $\alpha$ considered in this work is not very far from the last experimental point the results can still be trusted but have to be interpreted with care.

The inlet profiles retain the analytical form introduced in
section~\ref{sec:num}. For each parameter (cf. eq. \eqref{eq:inflowth}-\eqref{eq:inflowz} )
\begin{equation}
q\in
\{
\Omega_0,\Omega_1,\Omega_2,
U_0,U_1,U_2,r_1,r_2
\},
\end{equation}
the linear interpolation is given by
\begin{equation}
q(\alpha)
=
(1-\alpha)q_{0.92}
+
\alpha q_{0.98}.
\label{eq:parameter_alpha}
\end{equation}

\begin{table}[!htbp]
\centering
\begin{tabular}{>{\centering\arraybackslash}m{0.16\linewidth}
                >{\centering\arraybackslash}m{0.22\linewidth}
                >{\centering\arraybackslash}m{0.22\linewidth}}
\toprule
Parameter & $0.92$BEP & $0.98$BEP \\
\midrule
$\Omega_0$ & $0.31765$ & $0.26675$ \\
$\Omega_1$ & $-0.62888$ & $-0.79994$ \\
$\Omega_2$ & $2.25450$ & $3.35120$ \\
$U_0$      & $0.30697$ & $0.31501$ \\
$U_1$      & $0.01056$ & $0.07324$ \\
$U_2$      & $-0.31889$ & $-0.29672$ \\
$r_1$      & $0.46643$ & $0.36339$ \\
$r_2$      & $0.13051$ & $0.09304$ \\
\bottomrule
\end{tabular}
\caption{Parameters used in the inflow velocity profile definition \eqref{eq:inflowth}-\eqref{eq:inflowz} following \citet{susan2006analysis}.}
\label{tab:alpha_parameters}
\end{table}
%

It is important to distinguish parameter interpolation from direct velocity
interpolation. Since the velocity profile depends nonlinearly on the parameters (e.g. $r_1(\alpha)$ and $r_2(\alpha)$ appear inside
exponentials), the final profile generally does not satisfy
\begin{equation}
\bm{u}_{in}(\alpha)
=
(1-\alpha)\bm{u}_{in,0.92}
+
\alpha\bm{u}_{in,0.98}.
\end{equation}

\subsection{Automated search for \texorpdfstring{$Re_c(\alpha)$}{Rec(alpha)}}

The geometry was fixed to the reference cone,
$\gamma=8.5^\circ$, while the operating-point parameter was varied over
\begin{equation}
\alpha\in[-0.4,1].
\end{equation}
All calculations were performed with the mesh resolution parameter $n=30$ using {PETSc/SLEPc} solver interface available in \textsc{FreeFem++}.

The critical Reynolds number was determined through an automated bracketing
procedure. The Reynolds number was first varied with an increment of
$200$ until stable and unstable points were obtained on either side of the
instability threshold. The resulting interval was subsequently refined using a
safeguarded secant method combined with bisection. The search was terminated
when either $\displaystyle |\sigma|<10^{-10}$ or $\displaystyle Re_u-Re_s<0.5$.

For the reference operating point, $\alpha=0$, the procedure yields
\begin{equation}
Re_c(\alpha=0)=2342.6254,
\end{equation}
with 
\begin{equation}
\sigma_c\simeq5.4\times10^{-10},
\qquad
\omega_c\simeq-1.26236,
\end{equation}
for $n=30$. This result agrees with the independent calculation performed at
the reference cone angle and the same mesh resolution, thereby validating the
automated procedure.

\begin{figure}
\includegraphics[width=\linewidth]{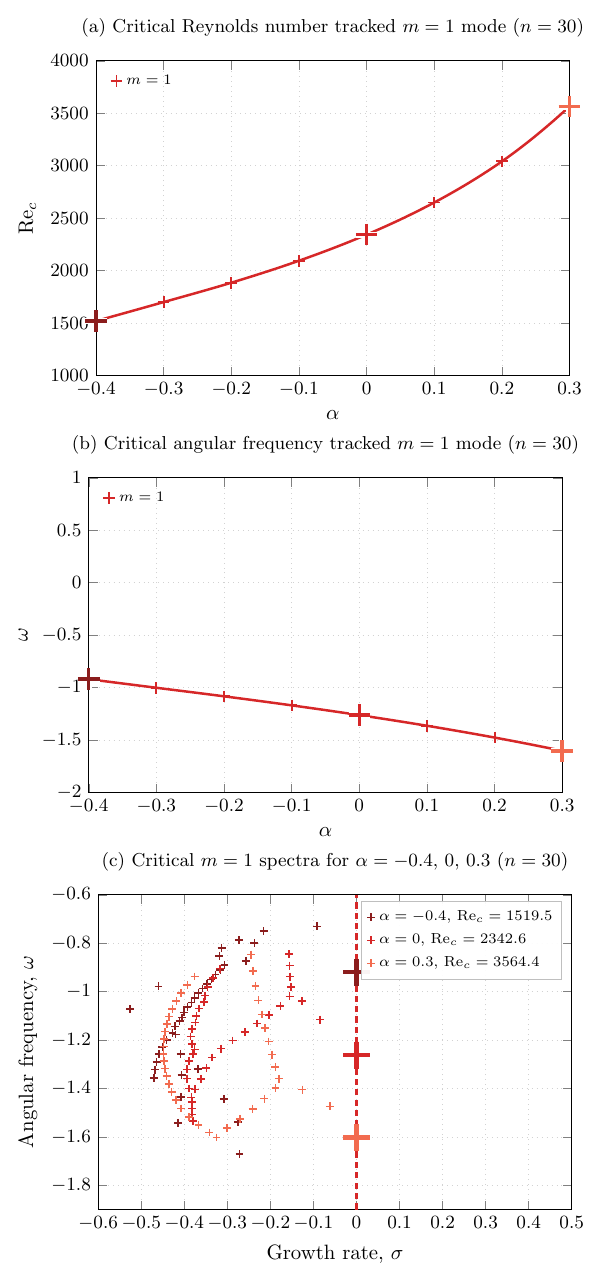}
\caption{Evolution of \(\mathrm{Re}_c\) and \(\omega\) of the
    tracked \(m=1\) mode with the operating-point parameter
    \(\alpha\), for \(n=30\), together with the critical spectra
    at \(\alpha=-0.4\), \(0\), and \(0.3\). In panel (c), the red dashed line denotes
    \(\sigma=0\), while the larger crosses identify the
    branch-selected eigenvalues.}
    \label{fig:Rec_alpha}
\end{figure}

Figure~\ref{fig:Rec_alpha} shows a clear dependence of the instability
threshold on the operating point. As \(\alpha\) decreases, the flow moves
farther from BEP and the \(m=1\) instability occurs at lower Reynolds
numbers. Conversely, increasing \(\alpha\) towards the \(0.98\)BEP
profile increases the critical Reynolds number. For \(\alpha>0.4\),
no crossing of the instability condition was found within the investigated
range, up to \(Re=5000\). In these cases, only the lower bound $Re_c>5000$ can be established.

To verify that the same instability branch is followed as \(\alpha\)
varies, the subset of the complete \(m=1\) spectra are compared for
\(\alpha=-0.4\), \(0\), and \(0.3\), each at its corresponding critical
Reynolds number (figure \ref{fig:Rec_alpha}c). The eigenvalue selected by the continuation procedure
remains in the same spectral region and can be clearly distinguished
from the neighbouring modes. This comparison therefore supports the
consistency of the branch tracking. The corresponding eigenmodes and base flows provide the same verification in physical
space (not plotted). The three
normalized modes have a similar spatial structure and axial
localization. Together with the spectral comparison, this indicates
that the same \(m=1\) instability branch is tracked over the considered
range of \(\alpha\), without a substantial change in mode shape.


\subsection{Validation with time integration}

The previous sections were based on \textsc{FreeFem++}, which was used to
compute stationary axisymmetric base flows in the meridional plane and to
solve the corresponding global linear stability problem. This approach does
not directly represent the three-dimensional structure that develops once
the instability is present. To complement this analysis, selected configurations were simulated with
\textsc{OpenFOAM}.

All the \textsc{OpenFOAM} calculations were performed for the reference geometry
\begin{equation}
    L_1=3.58,
    \qquad
    \gamma=8.5^\circ,
    \qquad
    R_2\simeq1.6.
\end{equation}
at the operating condition corresponding to $\alpha=-0.4$ and at a series of $Re$. For this operating condition $Re_{c,\alpha=-0.4}=1519.5$. The time integration is therefore performed for 2000 time units with dt=0.05 and at $Re\in(1000,2000)$ in order to validate the stability prediction and study the saturated amplitude scaling.

\subsection{Three-dimensional structure of the vortex rope}
\label{sec:openfoam_q}

The three-dimensional vortical structures were identified using the
\(Q\)-criterion. The velocity-gradient tensor can be decomposed into its
symmetric and antisymmetric parts,
\begin{equation}
    \nabla\mathbf{u}
    =
    \mathbf{S}+\mathbf{\Omega},
\end{equation}
with
\begin{equation}
    \mathbf{S}
    =
    \frac{1}{2}
    \left[
        \nabla\mathbf{u}
        +
        \left(\nabla\mathbf{u}\right)^T
    \right],
    \qquad
    \mathbf{\Omega}
    =
    \frac{1}{2}
    \left[
        \nabla\mathbf{u}
        -
        \left(\nabla\mathbf{u}\right)^T
    \right].
\end{equation}
Here, \(\mathbf{S}\) is the strain-rate tensor and
\(\mathbf{\Omega}\) is the rotation-rate tensor. The \(Q\)-criterion is
defined as
\begin{equation}
    Q
    =
    \frac{1}{2}
    \left(
        \|\mathbf{\Omega}\|^2
        -
        \|\mathbf{S}\|^2
    \right).
\end{equation}
Positive values of \(Q\) therefore identify regions in which the local
rotation rate dominates the strain rate. Positive-\(Q\) isosurfaces provide
a convenient representation of the coherent rotating structures \citep{Jeong_Hussain_1995} that could correspond to the coherent structure of the vortex rope.

\begin{figure}
\raggedright
$(a)\quad Re=1500$
\includegraphics[width=\linewidth]{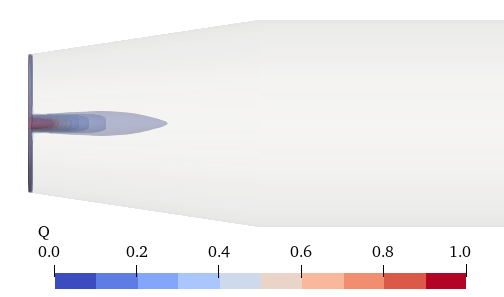}
\raggedright
$(b)\quad Re=1600$
\includegraphics[width=\linewidth]{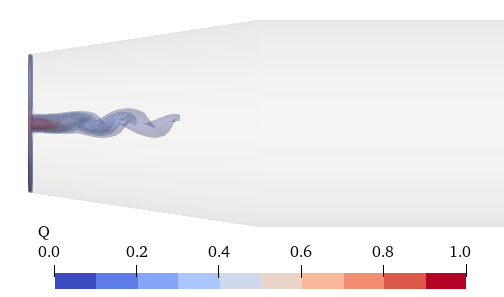}
\raggedright
$(c)\quad Re=2000$
\includegraphics[width=\linewidth]{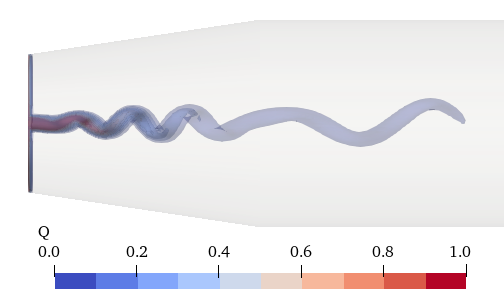}
\caption{Saturated steady state at Re=1500 (a) and two unsteady states for Re=1600 and Re=2000 (b-c) visualised with 10 isosurfaces of Q criterion $Q\in\{0.1,0.2,...,1\}$.}
\label{fig:openfoam_q}
\end{figure}

Figure~\ref{fig:openfoam_q} compares the three-dimensional structures
obtained for different Reynolds numbers while keeping the geometry fixed. At \(Re=1500\), which lies below the
instability threshold predicted by the \textsc{FreeFem++} analysis, no
persistent helical structure is observed. At \(Re=1600\), a well-defined
helical vortex develops in the draft tube. The same structure remains
present at \(Re=2000\), where the instability is more strongly established.
This transition between \(Re=1500\) and \(Re=1600\) is consistent with the
instability threshold \(Re_c\simeq1519\) predicted for this geometry by the
global linear stability analysis. Mesh convergence study for $Re=2000$ is presented in appendix \ref{app:mc}.


\subsection{Frequency validation}
\label{sec:openfoam_frequency}

\begin{figure*}
\includegraphics[width=\linewidth]{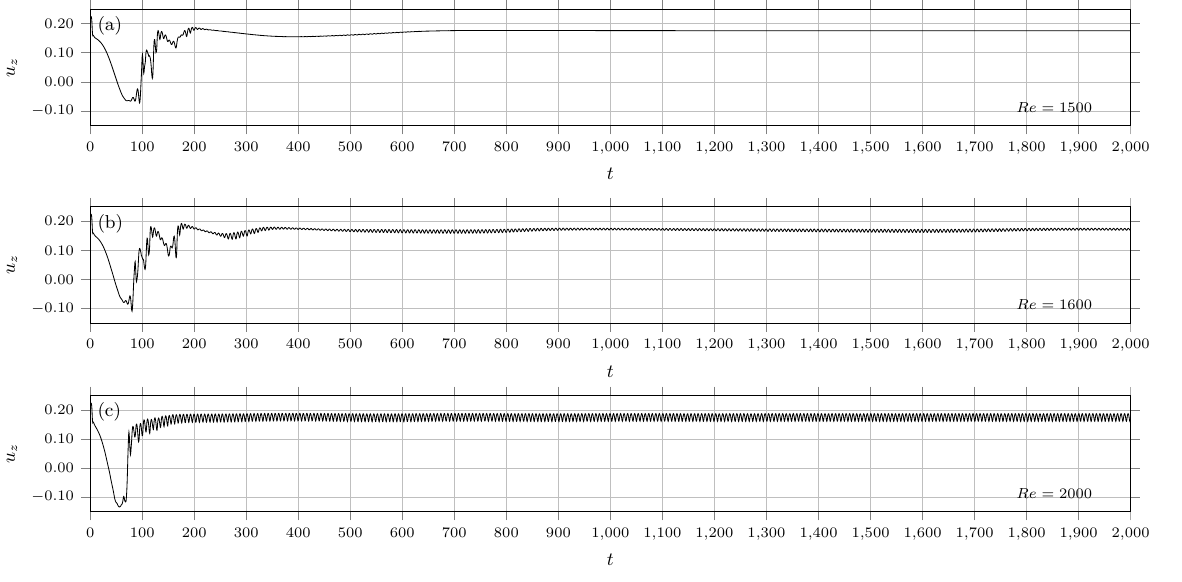}
\caption{Probe signal of axial velocity at  $(x,y,z)=(0.2,0,1)$ for three different $Re$. After the initial transient the signal is steady for Re=1500 (a) and reaches an unsteady limit cycle for Re=1600 (b) and Re=2000 (c).}
\label{fig:probes}
\end{figure*}

A second, quantitative comparison can be made using the oscillation
frequency. The temporal evolution of the three-dimensional flow was
monitored using velocity probes in the \textsc{OpenFOAM} domain. The
signal presented in Figure~\ref{fig:probes} considers the axial
velocity \(u_z\) measured at the selected probe. After the initial transient, the signal
is  either steady ($Re=1500$) or displays nearly periodic oscillations associated with the passage of the
precessing helical structure ($Re=1600,\ 2000$). At $Re=1600$ a slow and weak modulation of around 1000 time units can be observed in the signal. This may be because the state has not fully saturated at the limit cycle as this parameter value is quite close to the instability threshold. A longer simulation would resolved this issue, but the current results are retained as they capture the saturation mechanism with enough accuracy. Only the established regime, for \(t\geq1000\),
is retained for the frequency analysis.

The discrete Fourier transform is applied directly to the probe signal using the Fast Fourier Transform (FFT) algorithm in \textsc{MATLAB}. 
%
The zero-frequency coefficient simply corresponds to
the temporal mean,

\begin{equation}
    \widehat{u}_z(0)=\overline{u_z},
\end{equation}

and therefore does not affect the identification of the dominant non-zero
frequency.

For a real sinusoidal contribution of amplitude \(A_{\mathrm{osc}}\), the
positive- and negative-frequency Fourier coefficients each have an amplitude
equal to \(A_{\mathrm{osc}}/2\). The oscillation amplitude associated with the
dominant peak is therefore estimated as

\begin{equation}
    A_{\mathrm{osc}}
    =
    2
    \left|
        \widehat{u}_z
        \left(\omega_{\mathrm{FFT}}\right)
    \right|.
\end{equation}

\begin{figure}
\includegraphics[width=\linewidth]{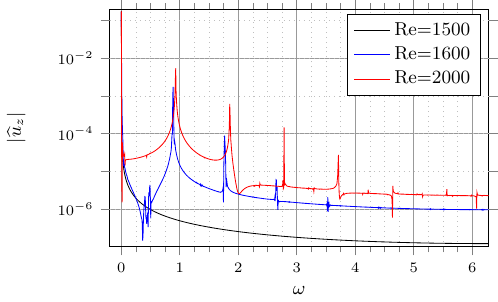}
\caption{Spectra computed for the signals shown in figure \ref{fig:probes} for $t\in(1000,2000)$. Signal is sampled at each tenth iteration which for the original $dt=5\times10^{-2}$ gives the maximum measurable angular frequency $2\pi$ due to Nyquist sampling criterion which is the right limit of the plot. Signal length of 1000 time units results in angular frequency accuracy $d\omega=2\pi/1000\approx0.0063$. }
\label{fig:probespec}
\end{figure}

The Fourier spectrum shown in Figure~\ref{fig:probespec} exhibits a clear
dominant peak associated with the periodic oscillation observed in the probe
signal. The dominant angular frequency extracted from the nonlinear
three-dimensional simulation is very close to the linear eigenfrequency
obtained independently with \textsc{FreeFem++} 

\begin{equation}
    \omega_{\mathrm{FFT},Re=1600} = 0.8854,
            \end{equation}
        \begin{equation}
        \omega_{\mathrm{FFT},Re=2000} = 0.9294, 
        \end{equation}
        \begin{equation}
-        \Im\left(\lambda_{\mathrm{FF++}}\right) = 0.9202.
\end{equation}

The close agreement between these two values is noteworthy, although exact
equality is not expected. The \textsc{FreeFem++} value corresponds to the
frequency of a linear eigenmode around the stationary axisymmetric base flow,
whereas the \textsc{OpenFOAM} frequency is measured from the nonlinear
three-dimensional flow after the instability has reached a saturated
oscillatory regime. The comparison therefore shows that the characteristic
frequency predicted by the linear stability analysis remains consistent with
that observed in the fully three-dimensional nonlinear flow. The difference between the values obtained with the linear stability analysis and nonlinear integration are expected for the supercritical Hopf bifurcation \citep{barkley2006linear,Sipp2007GlobalStability,mantivc2014self} lying at the origin of the laminar vortex rope in this system \citep{Gesla2026Vortex}. Small modifications of these values are expected upon mesh and temporal convergence studies in either \textsc{FreeFem++} or \textsc{OpenFOAM}. 

\begin{figure}
\includegraphics[width=\linewidth]{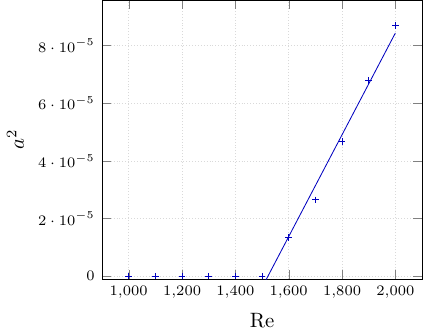}
\caption{Root-mean-square value for the probe signal fluctuation (eq. \eqref{eq:rms}). Linear dependence of the saturated amplitude squared in $Re$ is reported with $Re_c\approx1522.2$ estimated with the linear least-square fit plotted. }
\label{fig:satur}
\end{figure}

To confirm that the same supercritical saturation due to a Hopf bifurcation is retained for the $\alpha<0$ with respect to the results of \cite{Gesla2026Vortex}, the amplitude of the oscillation is estimated from the probe signal and analysed as a function of $Re$.  Similar signal as in figure \ref{fig:probes} is obtained for $Re=1000,1100,...,2000$. Amplitude of the oscillation is estimated by taking the root-mean-square value of the fluctuation signal
\begin{equation} \label{eq:rms}
a=\text{rms}(u_z(t)-\overline{u_z}(t))=\text{rms}(u'_z(t)).
\end{equation}
This is equivalent to the standard deviation of the original signal $u_z(t)$. The observable is computed for a statistically steady part $t>1600$ of the signal and plotted as a function of $Re$ in figure \ref{fig:satur}. Above the critical $Re$ the saturation amplitude depends linearly on $\sqrt{\nu_c-\nu}$ or equivalently $\sqrt{Re-Re_c}$ up to the leading order for a supercritical Hopf bifurcation. As seen in figure \ref{fig:satur}, the dependence $a^2(Re)$ is approximately linear which agrees with the expected amplitude scaling. Linear fit performed above $Re=1500$ can be used to estimate $Re_c\approx1522.2$. This value agrees well with the $Re_c=1519.5$ obtained from linear stability analysis.

Overall, the \textsc{OpenFOAM} simulations provide an independent
three-dimensional corroboration of the main physical picture obtained from
the global stability analysis : the helical structure appears above the predicted instability
threshold, and its saturated oscillation frequency remains remarkably close
to the frequency of the dominant linear \(m=1\) mode.

\section{Summary and outlooks}

The objective of this work was to determine how the geometry of a
simplified Francis-turbine draft tube and the operating condition imposed
at its inlet control the onset of the dominant helical instability. The
work combined stationary base flow calculations, global linear stability
analysis, large parametric studies and, finally, three-dimensional
time-dependent simulations.

We report, for the reference geometry and the dominant \(m=1\) eigenvalue,
the critical Reynolds number to be
\(Re_c\simeq2342.63\).  Mesh-sensitivity studies showed that the location of
this threshold converges with spatial resolution. This provided the numerical foundations for the subsequent parametric investigations. The variation of the draft tube geometry showed that the influence of the cone opening
cannot be reduced to a simple monotonic relation between diffuser angle and
stability. When \(L_1\) is kept fixed, the critical Reynolds number first
decreases and then increases with the opening angle, with a minimum near
\(\gamma=7.85^\circ\). At still larger angles, the recirculation region
progressively reaches the numerical outlet and eventually invalidates the
simple outflow treatment. Separating this backflow region from the
physically interpretable part of the stability map was therefore essential
to avoid attributing a physical meaning to outlet-localized numerical
modes. More importantly, the two-parameter investigation demonstrated that even a more unstable configuration can be obtained. At
\(Re=2500\), the strongest amplification in the investigated
\((L_1,\gamma)\) space was obtained for
\[
    L_1=2,
    \qquad
    \gamma=8^\circ,
    \qquad
    R_2\simeq1.344.
\]
This configuration becomes unstable at a lower Reynolds number than both
the reference geometry and the optimum obtained by varying the opening
angle alone. The relevant geometrical quantity is therefore not only the
total expansion of the draft tube, but also the diffuser length.

The operating-point variation showed that the instability threshold depends strongly on the turbine operating point. 
Moving farther
from BEP on the partial-load side lowers the critical Reynolds number of
the tracked \(m=1\) branch, whereas moving towards the \(0.98\)BEP profile
stabilizes the flow over the investigated range. This result is consistent
with the physical role of the residual swirl entering the draft tube:
geometry determines how the diffuser responds to the incoming swirling
flow, but the intensity and distribution of that swirl determine how close
the system already is to instability. 
 The final \textsc{OpenFOAM} calculations provided an independent three-dimensional
verification of the \textsc{FreeFem++} results. No persistent helical vortex was
observed at \(Re=1500\), whereas a coherent vortex rope developed at
\(Re=1600\) and remained present when the three-dimensional mesh resolution
was varied. Its structure became more pronounced at \(Re=2000\). This
transition is consistent with the critical Reynolds number obtained from
the linear stability analysis. In addition, the dominant frequency
extracted from an \textsc{OpenFOAM} probe through Fourier analysis closely matches
the imaginary part of the dominant \textsc{FreeFem++} eigenvalue. The linear
eigenmode can therefore be interpreted not only as a precursor of the
three-dimensional vortex rope but also as a quantitatively accurate
prediction of its characteristic oscillation frequency within the present
laminar model.

Taken together, these results provide a broader answer to the question of
vortex-rope formation in Francis-turbine draft tubes. The onset of the
instability is not controlled by a unique geometrical parameter and cannot
be prevented simply by increasing or decreasing the cone opening angle.
It results from an interaction between the residual swirl delivered by the
runner, viscous damping, the adverse pressure gradient generated by the
diffuser, and the size and location of the recirculation regions. An
effective draft-tube design must therefore be considered together with the
range of operating conditions for which the turbine is intended. A
geometry that is favourable at one operating point is not necessarily the
most stable, even though the optimisation of the draft tube design is rather an outlook of this work. From this perspective, operation close to the best-efficiency point is
beneficial not only from an energetic point of view but also because the
reduced residual swirl tends to move the system away from the helical
instability. Conversely, under partial-load conditions, the stronger swirl
can interact with an unfavourable diffuser expansion and promote the
formation of the precessing vortex rope. The practical design problem is
therefore one of jointly controlling the inlet swirl and the pressure
recovery through the draft tube while avoiding recirculation states that
strongly amplify the global \(m=1\) mode.

The conclusions remain subject to the simplifications of the present
model. The main parametric calculations use laminar axisymmetric base flows. In an industrial Francis turbine, turbulent momentum transport, runner--draft-tube interaction, cavitation and other three-dimensional unsteady effects may modify both the instability
threshold and its nonlinear saturation. The present critical Reynolds
numbers should therefore be interpreted as a controlled description of the
underlying instability mechanism rather than as direct operating limits for
a real machine.

Concerning the outlooks of the present study, a particularly interesting extension would be to combine operating
conditions farther from the BEP on the partial-load side with a
variation of the cone opening. The present operating-point study shows that
stronger residual swirl is associated with a lower critical Reynolds number,
while the corresponding critical base flows also exhibit a reduction of the
wall-attached recirculation region as \(\alpha\) decreases. This observation
suggests a possible competition between swirl and diffuser-induced
recirculation that deserves to be investigated deeper. In particular, it
would be valuable to determine whether increasing the cone opening at low
$\%$BEP can further weaken the wall recirculation while promoting a more
axis-centred recirculation region, and how such a modification of the
base flow would affect the structure, frequency and nonlinear appearance of
the vortex rope. The resulting rope could differ from that
observed for the operating points considered in the present study. 
Computing the
complete neutral surface
\[
    Re_c=Re_c(L_1,\gamma,\%\text{BEP})
\]
would provide a more complete description than the fixed-\(Re\) or fixed-\(\%\text{BEP}\) maps considered here. 

Finally, experimental validation would constitute
another important continuation of the present work. In particular, laminar
experiments performed with comparable inlet profiles and geometries would
allow a direct assessment of the predicted critical Reynolds numbers,
dominant frequencies and spatial structure of the \(m=1\) mode before
progressively extending the comparison towards more realistic turbulent
operating conditions.






%
%
%
%
%
%

\printcredits

\appendix
\section{Appendix : Mesh convergence} \label{app:mc}

\subsection{FreeFEM}

\begin{figure}
\includegraphics[width=\linewidth]{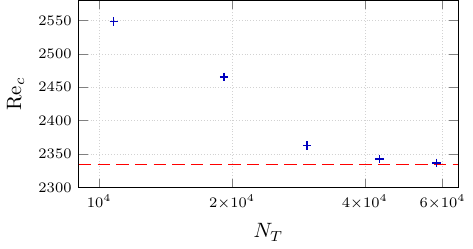}
\caption{Mesh sensitivity of the critical Reynolds number for the
    reference opening angle \(8.5^\circ\):
    evolution of the estimated critical
    Reynolds number with the number of triangles, represented
    using a logarithmic abscissa.}
    \label{fig:meshcff}
\end{figure}

The reference geometry was kept fixed, with
\begin{equation}
\arctan\left(\frac{R_2-R_1}{L_1}\right) = \arctan\left(\frac{1.6-1.063}{3.58}\right) \simeq 8.5^\circ.
\end{equation}
and the critical Reynolds number was estimated for several mesh sizes. For each mesh, the dominant $m=1$ eigenvalue was computed for different Reynolds numbers. The critical Reynolds number was then estimated by a local secant interpolation between two values of $Re$ enclosing the stability threshold $\sigma=0$. The resulting estimated $Re_c$ is plotted in figure \ref{fig:meshcff} for the data detailed in table \ref{tab:meshcff}.

\begin{table}
 \begin{tabular}{ccccc}
                \toprule
                Mesh parameter \(n\)
                & \(N_T\)
                & \(\mathrm{Re}_1\)
                & \(\mathrm{Re}_2\)
                & Estimated \(\mathrm{Re}_c\) \\
                \midrule
                15 & 10792 & 2540 & 2560 & 2548.42 \\
                20 & 19188 & 2460 & 2470 & 2465.68 \\
                25 & 29587 & 2300 & 2364 & 2363.10 \\
                30 & 43156 & 2340 & 2350 & 2342.63 \\
                35 & 58098 & 2320 & 2380 & 2336.96 \\
                \bottomrule
            \end{tabular}
            \caption{Mesh sensitivity of the critical Reynolds number for the reference opening angle \(8.5^\circ\):  values obtained for the five mesh resolutions. Parameter $n$ is approximate number of uniform divisions of a segment unit interval. Mesh is triangular and uniform in plane. }
            \label{tab:meshcff}
\end{table}

The results show that the estimated critical Reynolds number slightly
depends on the mesh resolution. This is expected, since the eigenvalue
problem is sensitive to the accuracy of the base flow and to the spatial
discretization of the perturbation fields. The variation of
\(\mathrm{Re}_c\) between the different meshes therefore provides an
estimate of the numerical uncertainty associated with the
discretization. The values obtained for the finer meshes remain
relatively close, indicating that the instability threshold is
reasonably converged with respect to the mesh.

These results motivate the use of different mesh resolutions depending
on the objective of the calculation. The \(n=25\) mesh provides a
sufficiently accurate and computationally inexpensive description of
the overall stability trends, and is therefore well suited to initial
exploratory parameter sweeps. It correctly identifies the region of the
instability threshold, while keeping the computational cost limited.

The opening-angle sweep is recomputed with the finer
mesh \(n=35\). 
 This refined calculation provides a more accurate critical
curve and allows the position of its minimum to be determined with
greater confidence. For the substantially larger two-parameter and
operating-point campaigns, the intermediate resolution \(n=30\) is
retained as a compromise between computational cost and accuracy. It
therefore provides the reference resolution for the large parametric
studies, while \(n=25\) is mainly used for exploratory calculations and
\(n=35\) for the refined determination of the opening-angle critical
curve.


\subsection{OpenFOAM}

The \(Re=2000\) calculation
was repeated with three different three-dimensional mesh resolutions. The
persistence of the same qualitative helical structure for the coarsened,
baseline, and refined meshes shows that the appearance of the vortex rope is
not associated with a particular spatial discretization. This provides a
first qualitative assessment of mesh independence. A quantitative comparison
of the oscillation amplitude and frequency obtained on the three meshes is
presented in table \ref{tab:meshcof}. For three spatial resolutions the observable \eqref{eq:rms} and the maximal peak frequency and amplitude of the spectrum for oscillatory modes are reported. Both values are similar for two finest meshes. The middle mesh is therefore chosen as a compromise between accuracy and computational cost. All of the computations are performed on 20 cores of the \texttt{jed} EPFL supercomputer. Time integration for 2000 time units with $dt=5\times10^{-2}$ takes between 4-40 hours depending on the mesh used, as listed in table \ref{tab:meshcof}.

\begin{table}
\begin{tabular}{cccccc}
                \toprule
$\text{n}_{\text{elem}}$ & $\text{rms}(u'_z)$&  $\max_{\omega\neq0}|\hat{u}_z|$   & $\omega$ & cores & wall time\\
                \midrule
780 520 & 0.0071& 0.0043 	& 0.9232 &20&4.6 h\\
1 816 500 & 	0.0093 & 0.0055 &	 0.9294 &  20 & 13.7 h \\
4 220 040 & 	0.0101 & 0.0056 &	 0.9232 &20&   41.6 h\\
                \bottomrule
\end{tabular}
\caption{Mesh convergence data for the \textsc{OpenFOAM} computations. Root-mean-square value of the velocity fluctuation and the maximum value of the peak amplitude together with the corresponding angular frequency obtained by the Fourier transform are reported. For an exactly sinusoidal signal the correspondence should be $\text{rms}(u'_z)=\sqrt{2}\max_{\omega\neq0}|\hat{u}_z|$. Departure from this value is the combined effect of further harmonics seen in the spectrum in figure \ref{fig:probespec}.}
\label{tab:meshcof}
\end{table}

\bibliographystyle{cas-model2-names}

\bibliography{biblio}



\end{document}